\documentclass{aa}

\usepackage{txfonts}
\usepackage{xcolor}
\usepackage{capt-of}
\usepackage{booktabs}

\usepackage{braket}
\usepackage{amsmath}
\usepackage{bm}
\usepackage{lineno}
\usepackage[hidelinks]{hyperref}
\usepackage[a]{esvect}
\makeatletter
\renewcommand*\aa@pageof{, page \thepage{} of \pageref*{LastPage}} 

\makeatother
\usepackage{amstext}
\usepackage[normalem]{ulem}

\usepackage{tabularx}
\usepackage{array}

\usepackage{graphicx}

\bibpunct{(}{)}{;}{a}{}{,}

\def\apjl{ApJ}
\def\apjs{ApJS}
\def\aap{A\&A}

\begin{document}

\title{Five new planets from revisiting the Keck/HIRES archives}

\author{
A.\ Binnenfeld\thanks{Corresponding author:
\email{avrahambinn@gmail.com}}\inst{\ref{inst1}}
}

\institute{
Institute of Physics, Laboratory of Astrophysics,
\'Ecole Polytechnique F\'ed\'erale de Lausanne (EPFL),
Observatoire de Sauverny, 1290 Versoix, Switzerland
\label{inst1}
}

\date{Received 31 August 2026 / Accepted 15 December 2026}

\abstract{

We present a search for planetary companions in the public Keck/HIRES radial-velocity (RV) archive. We selected targets outside the California Legacy Survey and excluded stars already known to host confirmed planets. From a final sample of 103 stars, we identify five planetary companions: HD~165109~b, HD~85488~b, HD~223869~b, HD~61995~b, and HD~25311~b. Their periods range from 337 to 939~d, their RV semi-amplitudes from 19 to 44~m\,s$^{-1}$, and their minimum masses from 0.91 to 2.05~$M_{\rm Jup}$. 
For three systems, HD~61995~b, HD~223869~b, and HD~25311~b, Doppler signals appeared in earlier analyses, but their planetary origin had not been established. The additional HIRES measurements allow us to refine their orbital solutions and confirm their planetary nature. We tested all five signals against sampling aliases, temporal incoherence, stellar activity, and alternative non-planetary interpretations. We also used the available photometric and astrometric information as additional constraints and compared the signals with earlier reductions of the same HIRES spectra.
For HD~31423, the extended HIRES series reveals a reversal in the RV trend and rules out the previously proposed extreme eccentricity of $e=0.990$. A joint fit to the HIRES velocities and the \textit{Gaia} Data Release 4 (DR4) astrometric orbit yields a companion mass of $0.226^{+0.020}_{-0.021}\,M_\odot$.
These results show that even well-studied spectroscopic archives can contain previously overlooked planetary signals.
}


\titlerunning{Five new planets from revisiting the Keck/HIRES archives}
\authorrunning{A. Binnenfeld}

\maketitle
\nolinenumbers

\section{Introduction}
\label{sec:intro}

Public spectroscopic archives provide an increasingly important resource for exoplanet searches, as observations collected across different programs are not always subjected to systematic companion searches. Measurements accumulated over decades benefit from their extended temporal baselines, which can turn a long-term trend into measurable curvature, a poorly sampled variation into a periodic signal, or a tentative periodicity into a coherent orbit observed over several cycles. Revisiting these data with updated reduction and analysis methods can therefore reveal planetary signals that were previously overlooked or insufficiently constrained.

The potential of this approach has been demonstrated in several archival radial velocity (RV) searches. Using archival spectra from the High Accuracy Radial velocity Planet Searcher (HARPS), \citet{Wright2016} identified three low-mass planets around Wolf~1061. Later, the construction of the public HARPS-RVBank \citep{Trifonov2020,Perdelwitz2024} enabled more systematic searches of the archive, including the discovery of the long-period giant planets HD~103891~b and HD~105779~b \citep{Sreenivas2022}, the highly eccentric Jovian planet GJ~2126~b \citep{Schorr2025}, and the proposed warm Neptune GJ~224~b \citep{Sturlesi2026}. In another example, \citet{Trifonov2019} used preexisting HARPS observations to characterize GJ~143 (TOI-186), for which the Transiting Exoplanet Survey Satellite (TESS) had detected only a single transit, and to confirm the two-planet system around HD~23472 (TOI-174). These studies show that public spectroscopic archives can support both blind planet discovery and the confirmation and characterization of systems initially identified through independent observations.

The High Resolution Echelle Spectrometer (HIRES) is a high-resolution optical echelle spectrograph that has been mounted on the 10-m Keck I telescope since 1994, providing Doppler measurements with meter-per-second precision over a long temporal baseline \citep{Vogt1994, Butler1996}. 

HIRES has been used in several major radial-velocity planet surveys. The Lick-Carnegie Exoplanet Survey published more than 60\,000 HIRES radial velocities for over 1600 stars \citep{Butler2017}, and the California Legacy Survey (CLS) carried out a homogeneous search of 719 nearby FGKM stars \citep{Rosenthal2021}. However, the Keck Observatory Archive contains HIRES data from many additional programs and targets. The public archive therefore offers an opportunity for a uniform, extended companion search \cite[e.g.,][]{Cumming2008}.

\citet{Teklu2025} expanded the earlier HIRES
catalogs, using publicly available observations obtained through
March 2023. The catalog contains precision RV measurements together with
activity indicators and instrumental-systematics corrections, providing a
natural starting point for the uniform search performed here. The paper is
structured as follows. Section~\ref{sec:Methods} describes the sample
construction, RV search, and validation framework. Section~\ref{sec:res}
presents the five planetary systems and the massive companion to HD~31423.
Section~\ref{sec:dis} discusses the results across different reductions and their main astrophysical implications.
Section~\ref{sec:conclusions} summarizes our conclusions. Appendix~\ref{app:posterior_distributions} shows the posterior distributions for the five planets.

\section{Methods}
\label{sec:Methods}

\subsection{RV sample and blind period search}
\label{sec:methods_sample}

We started from the updated public Keck/HIRES RV catalog of \citet{Teklu2025}. The catalog contains 78\,920 measurements of 1702 stars and extends the public HIRES time series through March 2023. We used the corrected velocities and their quoted uncertainties. For the search sample, we removed stars included in the CLS and stars listed as confirmed planet hosts in the NASA Exoplanet Archive \citep{christiansen2025}. 

This left 103 stars in the blind-search sample. The sample stars were searched with \texttt{RVSearch} \citep{Rosenthal2021}. At each trial period, \texttt{RVSearch} compared the Bayesian information criterion (BIC) of the current model with that of a model containing an additional circular Keplerian signal. Specifically,
\[
\Delta\mathrm{BIC}
=
\mathrm{BIC}_{\rm null}
-
\mathrm{BIC}_{\rm orbit},
\]
so that a large positive value favors the additional periodic signal. Candidate periods were identified as peaks in this \(\Delta\mathrm{BIC}\) periodogram.

The automated search produced 13 above-threshold detections. We reviewed their identities, literature status, time sampling, and basic RV behavior, and retained the six systems considered in this paper. The remaining detections were rejected because the available data did not sufficiently constrain the orbit or indicated a companion mass outside the planetary regime.

For each of the six systems retained for detailed analysis, we computed an
independent weighted generalized Lomb--Scargle (GLS) periodogram
\citep{Zechmeister2009}. Its purpose was to verify that the strongest
sinusoidal component in each RV series was consistent with the signal selected
by the Keplerian search and to provide a direct empirical estimate of its
significance. We used a linear frequency grid sampled at ten times the nominal
Rayleigh resolution over periods from 3~d to
\(P_{\max}=\min(2T,10\,000~\mathrm{d})\), where \(T\) is the observational
baseline.

The displayed GLS power is the fractional improvement in the weighted
chi-square relative to the null model,
\begin{equation}
p(f)=1-\frac{\chi^2(f)}{\chi^2_{\rm null}}.
\end{equation}
The weights were
\(w_i=(\sigma_i^2+s^2)^{-1}\), where \(s\) is the jitter fitted under the
null model and kept fixed during the GLS frequency scan.
Global false-alarm probabilities (FAPs) were
estimated from 10\,000 permutations of the standardized residuals of the
fitted null model. The periodograms are shown in Fig.~\ref{fig:all_systems_gls}.

Since an eccentric Keplerian RV curve is not well represented by a sinusoid \citep[see][]{Zucker2018,Binnenfeld2024}, a GLS search can divide its power between the orbital frequency and its harmonics.
We therefore repeated the search with a weighted two-harmonic periodogram,
which fits sine and cosine terms at both \(f\) and \(2f\) at each trial
frequency \citep{Baluev2009}. This periodogram was used only to identify
plausible period ranges, not to determine the final orbital parameters.
Each independent peak was refitted with a full eccentric Keplerian model,
allowing the period, eccentricity, phase, semi-amplitude, and jitter to vary,
with a linear trend included where required. As a final check, we also searched
the complete period range directly with the eccentric Keplerian model, without
initializing the fit near a periodogram peak. The resulting two-harmonic periodograms are shown in
Fig.~\ref{fig:eccentric_search}.

\subsection{Keplerian models and posterior sampling}
\label{sec:methods_orbits}

We fitted five basic RV models: a constant, a linear trend, a circular orbit, an eccentric orbit, and an eccentric orbit plus a linear trend. All models included an additive jitter term. Stellar parameters were taken from high-resolution spectroscopic studies and \textit{Gaia}-based analyses available for each target (see Table~\ref{tab:stellar_properties}).
We adopted the SHBoost masses of \citet{Khalatyan2024} for HD~165109,
HD~85488, HD~223869, HD~25311, and HD~31423. For HD~61995, which is
absent from SHBoost, we adopted the isochrone mass of \citet{Brewer2016},
using the corrected catalog \citep{Brewer2017}.

Final posterior distributions and Bayesian evidences were calculated with
the nested-sampling implementation in \texttt{dynesty}
\citep{Speagle2020}. We sampled \(\ln P\), \(\ln K\), the mean longitude
at a fixed reference epoch expressed in barycentric Julian date (BJD), the RV zero point, and \(\ln s\). For eccentric
models, we sampled \(\sqrt{e}\cos\omega\) and
\(\sqrt{e}\sin\omega\), using a \(\mathrm{Beta}(1,3)\) prior on \(e\),
truncated at \(e=0.95\). The priors on \(P\), \(K\), and \(s\) were
log-uniform. The period prior covered the full search interval from 3~d to
\(P_{\max}\). The allowed ranges were
\(0.1<K<200~\mathrm{m\,s^{-1}}\) and
\(0.02<s<100~\mathrm{m\,s^{-1}}\). Phase and zero point were assigned broad
uniform priors. When included, the linear-trend prior was uniform between
\(-100\) and \(+100~\mathrm{m\,s^{-1}\,yr^{-1}}\).

We used 350--500 live points and stopped when the estimated remaining change in $\ln Z$ fell below the threshold for each run (0.08 or 0.10). For all five planetary systems, essentially
all posterior probability was concentrated around the
period reported in Table~\ref{tab:orbital_parameters}.
Quoted values are posterior medians with 16th--84th percentile intervals.
For HD~61995, we sampled the adopted circular model directly and used a
separate eccentric fit to derive a one-sided 95\% upper limit on \(e\).
For HD~223869, we adopted the posterior of the eccentric model, which had moderately higher Bayesian evidence than the circular model, treating the measured
eccentricity as tentative.
Table~\ref{tab:mcmc_priors_diagnostics} lists the priors and sampling diagnostics for the five planets.
Figures~\ref{fig:corner_appendix_page1} and \ref{fig:corner_appendix_page2}
show the posterior distributions in the sampled eccentricity coordinates
$h=\sqrt{e}\cos\omega$ and $k=\sqrt{e}\sin\omega$ where applicable.

\subsection{Activity diagnostics}
\label{sec:methods_activity}

The HIRES catalog provides an $S$ index, an H\(\alpha\) index, and, for some
epochs, \(R'_{\rm HK}\). For the $S$ index and
H\(\alpha\), we calculated weighted periodograms over the same frequency
range used for the RV analysis. We measured the power at the orbital
frequency, its first harmonic \(2/P\), and its first subharmonic \(1/(2P)\).
Fixed-frequency FAPs and global periodogram FAPs were estimated with 10\,000
permutations of the indicator values.

We also measured the Spearman correlation between each activity indicator and
the residuals of the Keplerian models. Correlations were repeated
after removing a linear time dependence and after omitting one observing
season at a time. We also fitted RV models containing a linear activity
term and measured the resulting change in the orbital semi-amplitude and in
the BIC. The periodogram and correlation results are summarized in
Table~\ref{tab:activity_tests}, and the complete activity periodograms are
shown in Fig.~\ref{fig:activity_periodograms}.

\subsection{Aliases and predictive tests}
\label{sec:methods_robustness}

We used two sets of tests to determine whether a periodogram peak represented a stable orbital signal rather than an artifact of the sampling or of a small subset of the data. First, we calculated the weighted spectral window of each time series and identified the main daily, monthly, and annual aliases of the candidate period. For each candidate and alias pair, we generated 2000 synthetic data sets at the actual observing times under each period hypothesis. Gaussian noise was added using the measurement uncertainties and the fitted RV jitter. Both periods were then fitted to every realization and compared through their maximum log likelihoods. This allowed us to test whether the signal can be produced by an injected alias.

We also performed a chronological predictive test. At several time cuts, the orbital parameters were fitted using only the earlier measurements and were then considered fixed while evaluating the later observations. The predictive likelihood was compared with that of a constant or trend-only model. A blind period search of the early subsets was also used to determine whether the final period emerged independently as the time baseline and phase coverage increased. This test distinguishes a signal that merely fits the complete data set from one that successfully predicts measurements obtained at later epochs.

\subsection{Photometric and astrometric checks}
\label{sec:methods_external}

We searched the Mikulski Archive for Space Telescopes (MAST) for public TESS light curves at the position of each star \citep{Ricker2015, Guerrero2021}. Short-period variability was checked with a sector-by-sector periodogram and autocorrelation function \citep[see][]{McQuillan2013}. Transit constraints were based on the RV posterior. For every posterior draw, we propagated the conjunction time into each TESS sector and compared it with the actual observed cadences. We calculated the expected duration of a central transit and recorded the
fraction of posterior draws for which the full predicted transit duration
was covered by observations. When the coverage was useful, central 1-\(R_{\rm Jup}\) transits were injected into the observed cadences to measure the recovery fraction.

For the initial \textit{Gaia} Data Release 3 (DR3) astrometric checks \citep{GaiaDR3}, we inspected
the renormalized unit-weight error (RUWE), astrometric excess noise,
duplication flags, and the \textit{Gaia} non-single-star tables. We also
checked long-baseline proper-motion information from the
\textit{Hipparcos}--\textit{Gaia} Catalog of Accelerations and
published proper-motion-anomaly measurements
\citep{Brandt2021,Kervella2019}.
We found no entries for the five planet hosts in the \textit{Gaia} Data Release 4 (DR4)
two-body orbit, multiple-orbit, or astrometric acceleration tables
\citep{DR4-DPACP-297}.
For HD~31423, we used the DR4 astrometric orbit in the joint fit
described in Sect.~\ref{subsubsec:hd31423}.

\section{Results}
\label{sec:res}

We first present the five newly detected planetary systems, followed by the massive companion to HD~31423. For each system, we describe the preferred RV model and the main tests of aliases, temporal coherence, and stellar activity. TESS photometry and astrometric information are discussed where they provide useful additional constraints.
The adopted stellar properties are listed in
Table~\ref{tab:stellar_properties}. The final orbital solutions and derived
companion properties are summarized in
Table~\ref{tab:orbital_parameters}.

\begin{figure}
\includegraphics[width=\linewidth]
{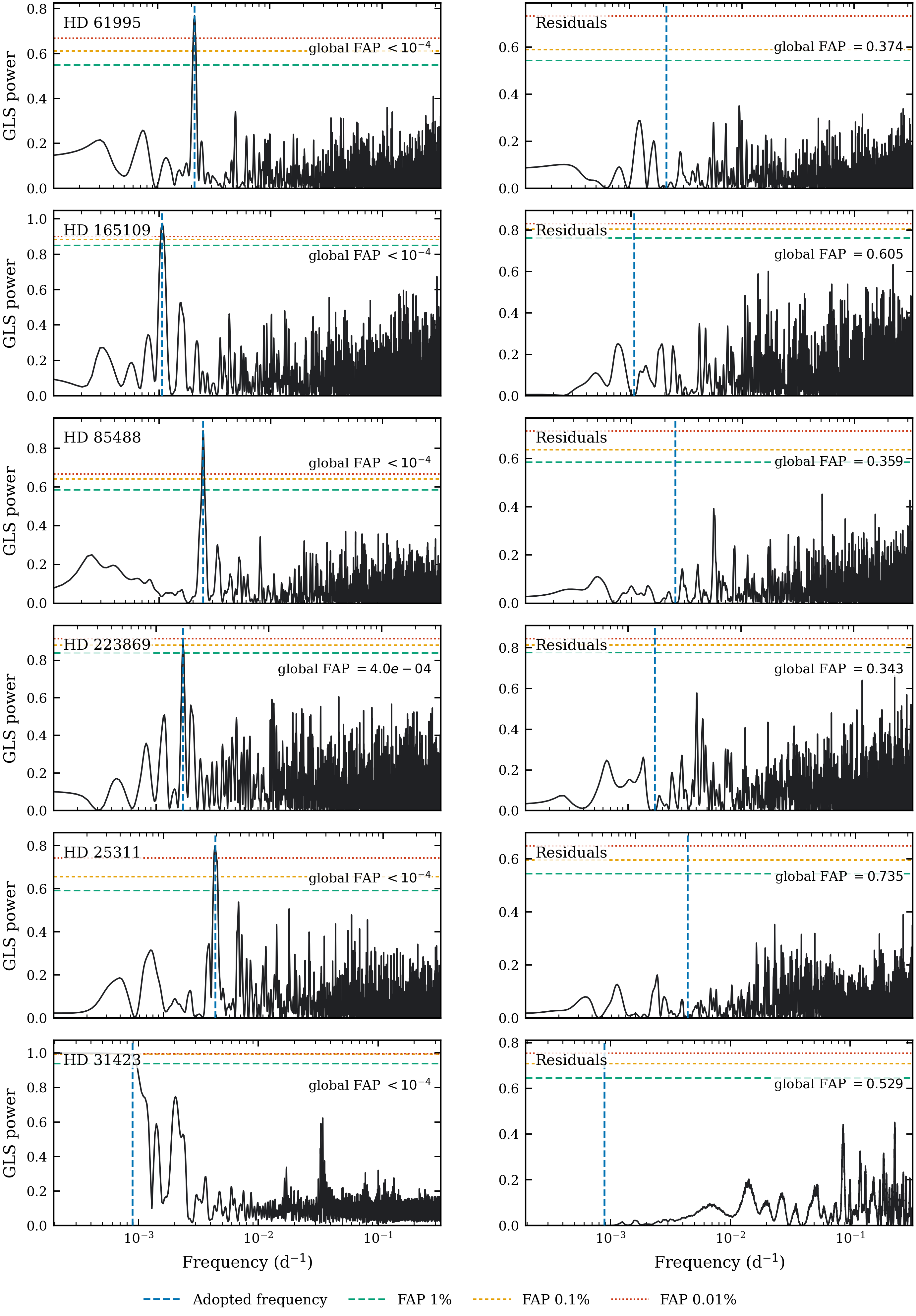}
\caption{GLS periodograms of raw RVs (left) and residuals (right). The GLS power is normalized to the fractional improvement in the weighted chi-square relative to the null model.
Horizontal lines show the 1\%, 0.1\%, and 0.01\% global FAP levels from
10\,000 permutations. Vertical dashed lines indicate the adopted orbital
frequencies for the five planets and the \textit{Gaia} DR4 astrometric
frequency for HD~31423. For the latter, the residuals are relative to
a cubic trend. The search extends from 3~d to $P_{\max}$, given in
Table~\ref{tab:mcmc_priors_diagnostics} for the planets and equal to
5104.0~d for HD~31423.}
\label{fig:all_systems_gls}
\end{figure}

\begin{figure}
\includegraphics[width=\linewidth]
{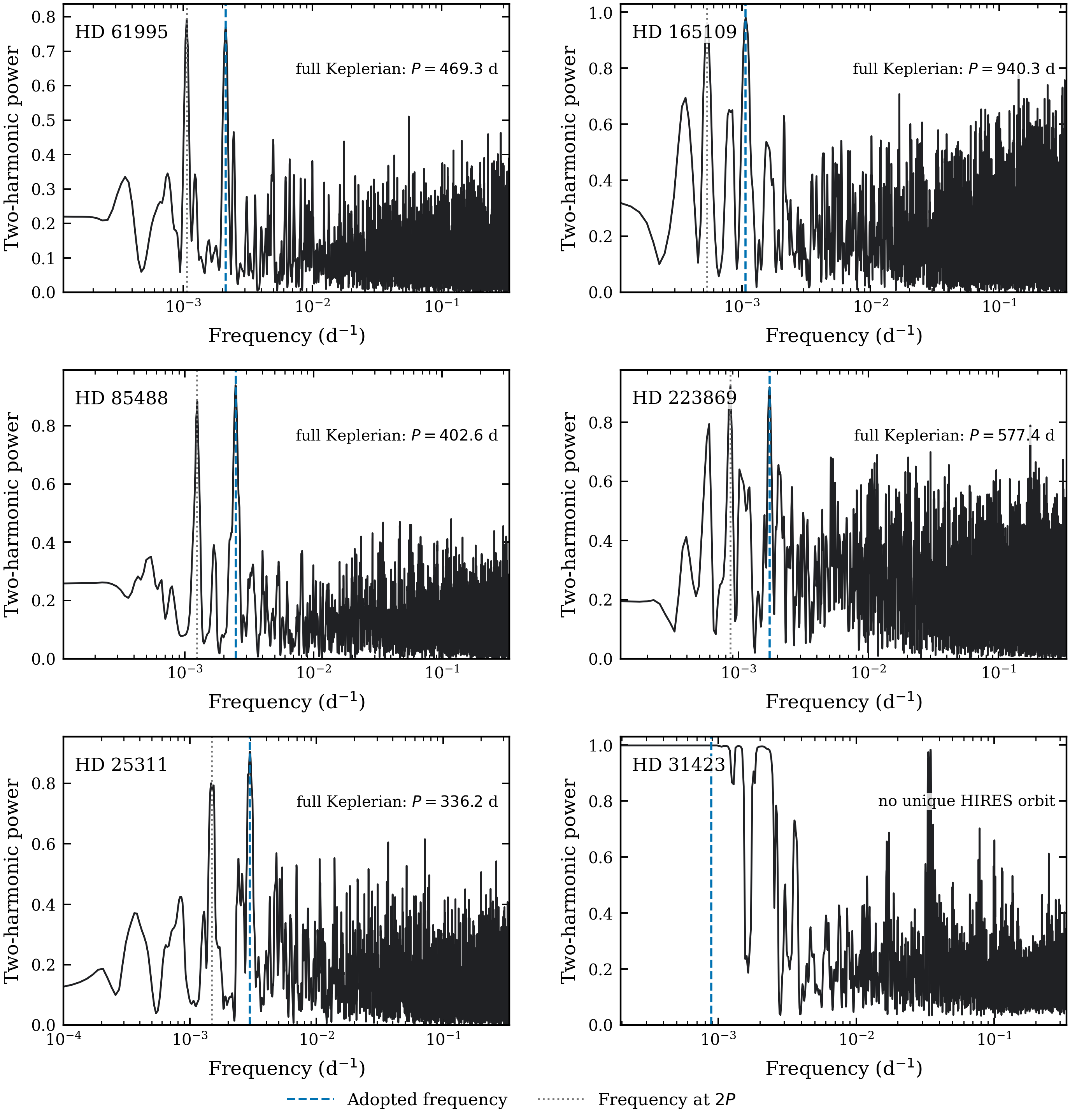}
\caption{Weighted two-harmonic RV periodograms. Blue dashed lines mark the same
frequencies as in Fig.~\ref{fig:all_systems_gls}. Gray dotted lines
mark half the orbital frequency for each planet.}
\label{fig:eccentric_search}
\end{figure}

\begin{figure}
\includegraphics[width=\linewidth]
{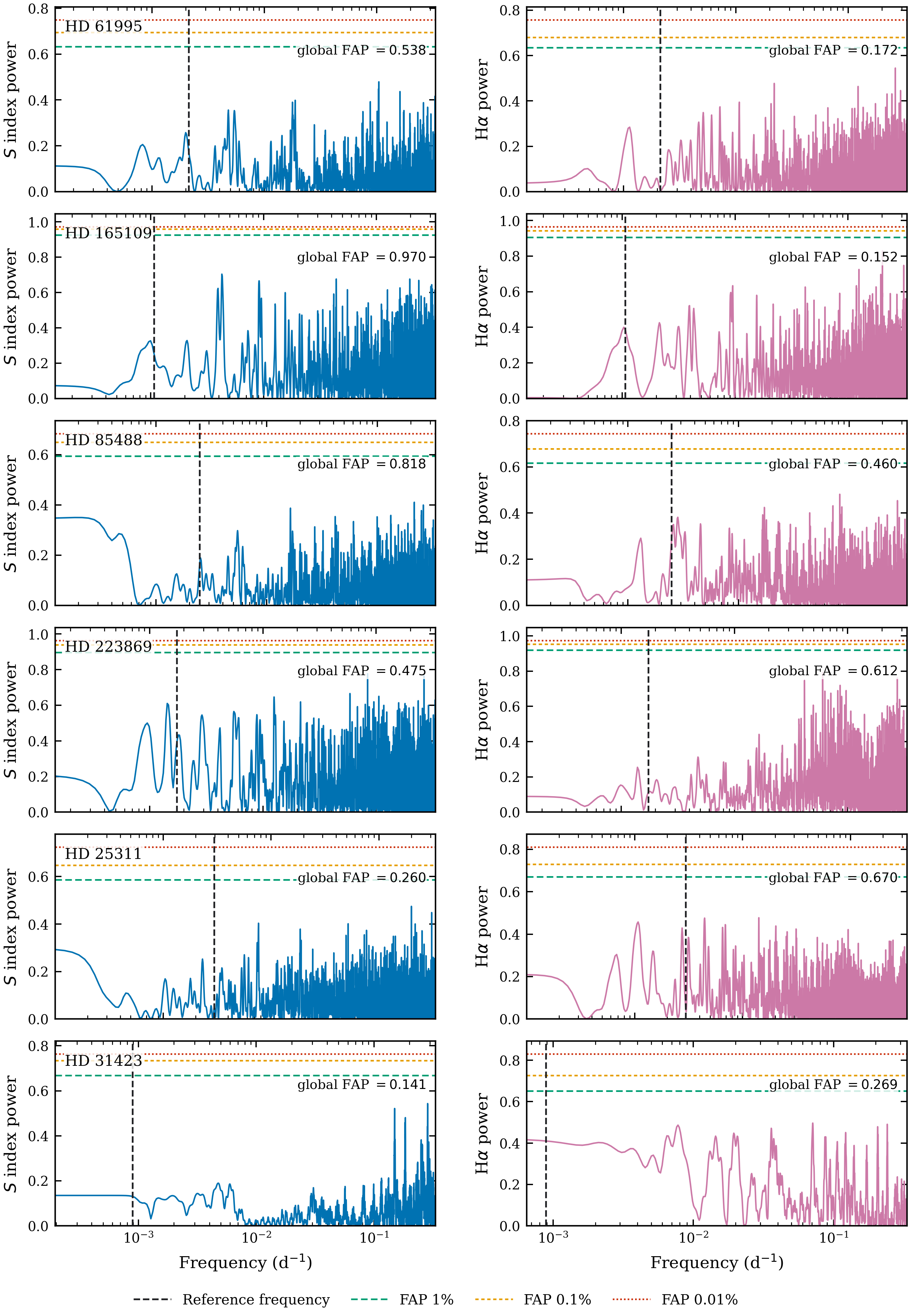}
\caption{GLS periodograms of HIRES activity indicators.
The left and right columns show the $S$ index and H$\alpha$, respectively.
Vertical and horizontal lines have the same meanings as in
Fig.~\ref{fig:all_systems_gls}. Each panel gives the global FAP of its highest peak.}
\label{fig:activity_periodograms}
\end{figure}

\begin{table*}
\centering
\caption{Activity periodograms and correlations with Keplerian RV residuals.}
\label{tab:activity_tests}
\small
\setlength{\tabcolsep}{4pt}
\begin{tabular*}{\textwidth}{@{\extracolsep{\fill}}llcccccc}
\hline\hline
Star & Indicator &
\(P/2\) & \(P\) & \(2P\) &
Global FAP & $\rho_{\rm res}$ & $p_{\rho}$ \\
\hline
HD~61995  & $S$ index   & 0.156/0.105 & 0.172/0.0817 & 0.113/0.201  & 0.538 & $-0.057$ & 0.762 \\
HD~61995  & H$\alpha$ & 0.036/0.653 & 0.008/0.914  & 0.250/0.0281 & 0.172 & $+0.325$ & 0.091 \\
HD~165109 & $S$ index   & 0.314/0.106 & 0.259/0.198  & 0.075/0.664  & 0.970 & $+0.257$ & 0.355 \\
HD~165109 & H$\alpha$ & 0.424/0.0447 & 0.388/0.0585 & 0.052/0.782 & 0.152 & $-0.120$ & 0.671 \\
HD~85488  & $S$ index   & 0.099/0.232 & 0.163/0.0818 & 0.028/0.676  & 0.818 & $+0.014$ & 0.941 \\
HD~85488  & H$\alpha$ & 0.070/0.384 & 0.277/0.0139 & 0.250/0.0247 & 0.460 & $-0.094$ & 0.622 \\
HD~223869 & $S$ index   & 0.005/0.979 & 0.384/0.0845 & 0.449/0.0435 & 0.475 & $+0.262$ & 0.366 \\
HD~223869 & H$\alpha$ & 0.014/0.935 & 0.110/0.565  & 0.079/0.679  & 0.612 & $-0.345$ & 0.226 \\
HD~25311  & $S$ index   & 0.046/0.485 & 0.048/0.477  & 0.018/0.758  & 0.260 & $-0.083$ & 0.640 \\
HD~25311  & H$\alpha$ & 0.038/0.615 & 0.051/0.501  & 0.322/0.0064 & 0.670 & $-0.045$ & 0.815 \\
\hline
\end{tabular*}

\tablefoot{The $P/2$, $P$, and $2P$ columns give the GLS power and the
fixed-frequency permutation FAP, separated by a slash. Global FAP refers to the
highest peak in each periodogram. The last two columns give the Spearman
correlation coefficient between the indicator and the RV residuals and its
two-sided $p$-value.}
\end{table*}

\newcommand{\src}[1]{\textsuperscript{\normalfont #1}}

\begin{table*}
\centering
\caption{Adopted stellar properties of six HIRES targets.}
\label{tab:stellar_properties}
\footnotesize
\setlength{\tabcolsep}{2.3pt}

\begin{tabular*}{\textwidth}{@{\extracolsep{\fill}}llccccccc}
\hline\hline
Star & Spectral type &
$d$ & $T_{\rm eff}$ & $\log g$ & $[\mathrm{Fe/H}]$ &
$M_\star$ & $R_\star$ & $L_\star$ \\
& & (pc) & (K) & (cgs) & (dex) &
($M_\odot$) & ($R_\odot$) & ($L_\odot$) \\
\hline

HD~61995 & G5 III/IV &
$94.1\pm0.3$\src{G} &
$4989\pm60$\src{B} &
$3.26\pm0.07$\src{B,G} &
$-0.05\pm0.04$\src{B} &
$1.38\pm0.13$\src{B} &
$4.64\pm0.26$\src{B,G} &
$12.0\pm1.5$\src{D} \\

HD~165109 & G8/K0 III &
$98.8\pm0.4$\src{G} &
$4975\pm65$\src{A,G} &
$3.23\pm0.08$\src{A,G} &
$-0.04\pm0.06$\src{A}\tablefootmark{a} &
$1.337\pm0.157$\src{S} &
$4.88\pm0.15$\src{G} &
$13.59\pm0.70$\src{G} \\

HD~85488 & K5 V &
$20.524\pm0.012$\src{G} &
$4357\pm100$\src{Y} &
$4.54\pm0.06$\src{G,Y} &
$+0.15\pm0.12$\src{G,Y} &
$0.725\pm0.056$\src{S} &
$0.772\pm0.020$\src{G,Y,K} &
$0.184\pm0.010$\src{G} \\

HD~223869 & K0 III &
$92.11\pm0.30$\src{G} &
$4830\pm50$\src{L} &
$3.20\pm0.15$\src{L} &
$0.00\pm0.10$\src{L} &
$1.247\pm0.110$\src{S} &
$4.38\pm0.20$\src{L,K} &
$9.55\pm0.80$\src{L} \\

HD~25311 & F8 IV/V &
$105.17\pm0.35$\src{G} &
$6185\pm60$\src{B} &
$4.08\pm0.06$\src{B} &
$+0.20\pm0.07$\src{B} &
$1.307\pm0.090$\src{S} &
$1.82\pm0.10$\src{B,G,K} &
$4.38\pm0.45$\src{D} \\

HD~31423 & F5 IV &
$61.920\pm0.060$\src{D4} &
$6603\pm80$\src{B} &
$3.95\pm0.07$\src{B,G} &
$+0.07\pm0.08$\src{B} &
$1.454\pm0.207$\src{S} &
$2.11\pm0.12$\src{B,K} &
$7.6\pm0.9$\src{B} \\

\hline
\end{tabular*}

\vspace{2pt}
\tablefoot{\tablefoottext{a}{For HD~165109 we used the APOGEE DR17
$[\mathrm{M/H}]$ measurement as a proxy for $[\mathrm{Fe/H}]$.}
D denotes luminosities derived here from the adopted stellar parameters.
D4 denotes the inverse of the \textit{Gaia} DR4 orbital parallax, with its
formal uncertainty.}
\tablebib{G = \textit{Gaia} DR3 \citep{GaiaDR3},
D4 = \textit{Gaia} DR4 \citep{DR4-DPACP-297},
B = \citet{Brewer2016}, S = SHBoost \citep{Khalatyan2024},
A = APOGEE DR17 \citep{APOGEEDR17}, Y = \citet{Yee2017},
L = \citet{Luck2015}, K = \citet{Kervella2019}.}
\end{table*}
\begin{table*}
\centering
\caption{Adopted RV solutions and derived properties of five planets.}
\label{tab:orbital_parameters}
\renewcommand{\arraystretch}{1.20}
\small
\setlength{\tabcolsep}{4.0pt}

\begin{tabular*}{\textwidth}{@{\extracolsep{\fill}}lccccc}
\hline\hline
Parameter &
HD~61995 b &
HD~165109 b &
HD~85488 b &
HD~223869 b &
HD~25311 b \\
\hline

RV model &
circular &
eccentric &
eccentric &
eccentric &
eccentric $+$ trend \\

$P$ (d) &
$469.3^{+2.9}_{-2.6}$ &
$939.1^{+4.3}_{-4.9}$ &
$402.59^{+0.90}_{-0.83}$ &
$576.7^{+2.9}_{-2.8}$ &
$336.5^{+1.7}_{-1.6}$ \\

$K$ (m\,s$^{-1}$) &
$19.2^{+1.7}_{-1.8}$ &
$32.9^{+1.5}_{-1.5}$ &
$36.8^{+1.7}_{-1.8}$ &
$43.9^{+3.7}_{-3.6}$ &
$40.5^{+5.1}_{-3.6}$ \\

$e$ &
$0$ (fixed) &
$0.079^{+0.042}_{-0.047}$ &
$0.197^{+0.038}_{-0.041}$ &
$0.136^{+0.080}_{-0.076}$ &
$0.460^{+0.081}_{-0.071}$ \\

$\omega$ (deg) &
\ldots &
$34^{+36}_{-36}$ &
$147^{+14}_{-14}$ &
$77^{+39}_{-44}$ &
$-38.2^{+9.6}_{-8.5}$ \\

$\lambda_{\rm ref}$ (deg) &
$160.8^{+5.2}_{-5.6}$ &
$-56.7^{+2.6}_{-2.6}$ &
$13.8^{+2.2}_{-2.3}$ &
$61.9^{+4.1}_{-4.1}$ &
$-127.5^{+8.9}_{-8.5}$ \\

$t_{\rm ref}$ (BJD$-2\,450\,000$) &
$7974.467$ &
$7106.034$ &
$7351.382$ &
$7391.445$ &
$5164.709$ \\

$\dot{\gamma}$ (m\,s$^{-1}$\,yr$^{-1}$) &
\ldots &
\ldots &
\ldots &
\ldots &
$6.99^{+0.70}_{-0.69}$ \\

$s$ (m\,s$^{-1}$) &
$7.2^{+1.1}_{-0.91}$ &
$3.66^{+0.97}_{-0.70}$ &
$5.69^{+0.94}_{-0.71}$ &
$10.2^{+2.3}_{-1.6}$ &
$6.3^{+1.1}_{-0.93}$ \\

\hline

$M_{\rm p}\sin i$ ($M_{\rm Jup}$) &
$0.91^{+0.10}_{-0.10}$ &
$1.91^{+0.18}_{-0.18}$ &
$1.053^{+0.074}_{-0.074}$ &
$2.05^{+0.22}_{-0.21}$ &
$1.46^{+0.16}_{-0.13}$ \\

$a$ (au) &
$1.316^{+0.040}_{-0.043}$ &
$2.068^{+0.078}_{-0.084}$ &
$0.959^{+0.024}_{-0.025}$ &
$1.460^{+0.042}_{-0.044}$ &
$1.036^{+0.023}_{-0.024}$ \\

\hline
\end{tabular*}

\vspace{2pt}
\tablefoot{Values are posterior medians with 16th--84th percentile intervals.
The period prior spans 3~d to $P_{\max}=\min(2T,10\,000~\mathrm{d})$.
The phase parameter is the mean longitude
$\lambda_{\rm ref}=M(t_{\rm ref})+\omega$. We omit the arbitrary RV
zero point $\gamma$. Minimum masses and semimajor axes include the
stellar mass uncertainties from Table~\ref{tab:stellar_properties}.}
\end{table*}

\begin{table*}
\centering
\caption{Priors and nested-sampling diagnostics for five planetary RV models.}
\label{tab:mcmc_priors_diagnostics}
\small
\setlength{\tabcolsep}{4.0pt}

Panel A. Priors\par\smallskip
\begin{tabular*}{\textwidth}{@{\extracolsep{\fill}}llll}
\hline\hline
Physical parameter & Sampled coordinate & Prior & Allowed range \\
\hline
$P$ & $\ln P$ & log-uniform & $3~\mathrm{d}<P<P_{\max}$ \\
$K$ & $\ln K$ & log-uniform & $0.1<K<200$ m s$^{-1}$ \\
$e,\omega$ &
$h=\sqrt{e}\cos\omega$, $k=\sqrt{e}\sin\omega$ &
$e\sim\mathrm{Beta}(1,3)$; uniform $\omega$ &
$0\leq e<0.95$ \\
$\lambda_{\rm ref}$ &
$\lambda_{\rm ref}$ &
uniform &
$-\pi<\lambda_{\rm ref}<\pi$ \\
$\gamma$ &
$\gamma$ &
uniform &
$v_{\min}-2\Delta_v<\gamma<v_{\max}+2\Delta_v$ \\
$\dot{\gamma}$ &
$\dot{\gamma}$ &
uniform &
$-100<\dot{\gamma}<100$ m s$^{-1}$ yr$^{-1}$ \\
$s$ &
$\ln s$ &
log-uniform &
$0.02<s<100$ m s$^{-1}$ \\
\hline
\end{tabular*}

\medskip
Panel B. Nested-sampling runs\par\smallskip
\begin{tabular*}{\textwidth}{@{\extracolsep{\fill}}llccccc}
\hline\hline
Star & Posterior model & $P_{\max}$ (d) & $N_{\rm live}$ &
$\Delta\ln Z_{\rm stop}$ & $\ln Z$ & Mode mass \\
\hline
HD~61995  & circular &
8440.7 & 500 & 0.08 & $-155.72\pm0.24$ & 1.000000 \\
HD~165109 & eccentric &
8791.8 & 350 & 0.10 & $-78.88\pm0.31$ & 1.000000 \\
HD~85488  & eccentric &
8805.8 & 350 & 0.10 & $-134.09\pm0.32$ & 1.000000 \\
HD~223869 & eccentric &
8058.1 & 400 & 0.10 & $-98.17\pm0.26$ & 0.999905 \\
HD~25311  & eccentric $+$ trend &
10\,000 & 350 & 0.10 & $-144.69\pm0.35$ & 1.000000 \\
\hline
\end{tabular*}

\vspace{2pt}
\tablefoot{Here $T$ is the time baseline, $P_{\max}=\min(2T,10\,000~\mathrm{d})$,
and $\Delta_v=\max(v_{\max}-v_{\min},20~\mathrm{m\,s^{-1}})$.
We omitted $h$ and $k$ for the circular orbit of HD~61995 and included
$\dot{\gamma}$ only for HD~25311. Mode mass is the posterior probability
in the adopted period family. Section~\ref{subsubsec:hd31423} describes
the separate joint HIRES--\textit{Gaia} fit for HD~31423.}
\end{table*}

\subsection{HD 165109}
\label{subsec:hd165109}

\begin{figure}
    \centering
    \includegraphics[width=\hsize]{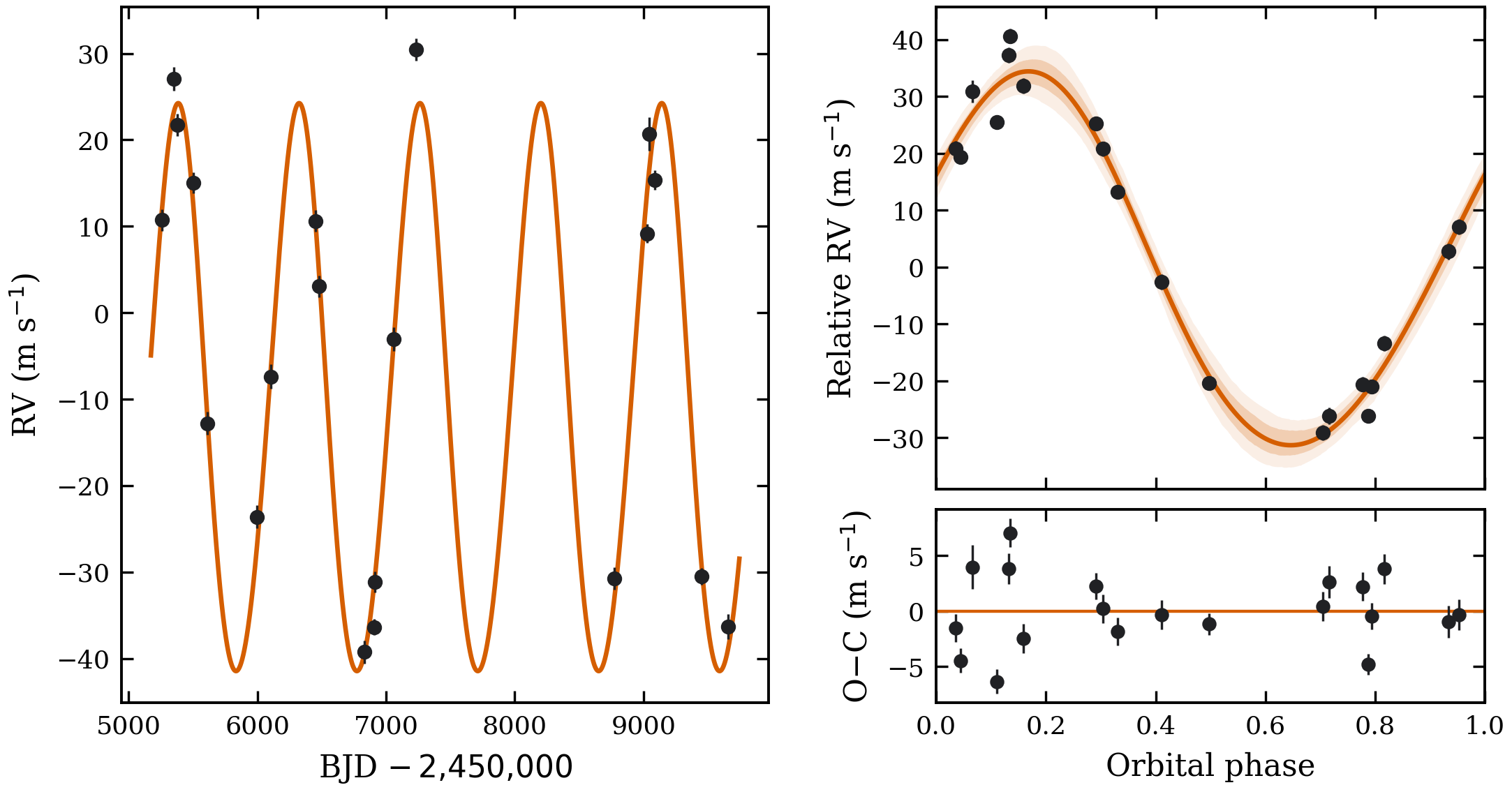}
    \caption{
    HIRES radial velocities of HD~165109. The left panel shows the
    measurements as a function of time together with the median-parameter
    Keplerian model. The upper-right panel shows the phase-folded RVs; the
    dark and light shaded regions contain 68\% and 95\% of the posterior
    model predictions. The lower-right panel shows the residuals from the
    model. Error bars represent the internal RV uncertainties.
    }
    \label{fig:HD165109_orbit}
\end{figure}

HD~165109 was observed with HIRES at 20 epochs spanning 12 years. The
RVs show a strong signal with
\(P=939.1^{+4.3}_{-4.9}\)~d and
\(K=32.9^{+1.5}_{-1.5}\)~m~s\(^{-1}\)
(see Figs.~\ref{fig:all_systems_gls} and
\ref{fig:HD165109_orbit}). The Keplerian model is strongly preferred
over a constant-velocity model, with
\(\Delta\mathrm{BIC}=65.3\), and the RV periodogram gives a global
\(\mathrm{FAP}<10^{-4}\). The full eccentric search recovers the same period, with the next
independent Keplerian mode disfavored by \(\Delta\mathrm{BIC}=50.8\).
After subtracting the adopted orbit, the residual periodogram has a global
FAP of 0.605 and shows no additional coherent signal.

The fitted eccentricity is
\(e=0.079^{+0.042}_{-0.047}\), with a one-sided 95\% upper limit of
\(e<0.150\). However, the eccentric model improves the BIC by only
0.94 relative to a circular orbit, and we therefore do not consider the
eccentricity to be significantly detected. The fitted RV jitter is
\(3.66^{+0.97}_{-0.70}\)~m~s\(^{-1}\), approximately an order of
magnitude smaller than the orbital semi-amplitude.

The signal remains coherent across the full observing baseline, which
covers 4.7 orbital cycles and includes a 1542-d gap. A fit to the 14
measurements obtained before this gap correctly predicts the phase of
the six later measurements. The signal also remains significant after
removing any individual epoch or observing season. We find no
corresponding periodicity in either the $S$ index or H\(\alpha\), and
including either activity indicator in the RV model changes \(K\) by
less than 2\%. The available TESS light curves show low photometric
variability and no stable rotation period that could explain the RV
signal.

Adopting \(M_\star=1.337\pm0.157\,M_\odot\), the Keplerian solution
implies
\(M_{\rm p}\sin i=1.91^{+0.18}_{-0.18}\,M_{\rm Jup}\) and
\(a=2.068^{+0.078}_{-0.084}\)~au. We therefore identify the signal as
the new long-period giant planet HD~165109~b.

\subsection{HD 85488}
\label{subsec:hd85488}

\begin{figure}
    \centering
    \includegraphics[width=\hsize]{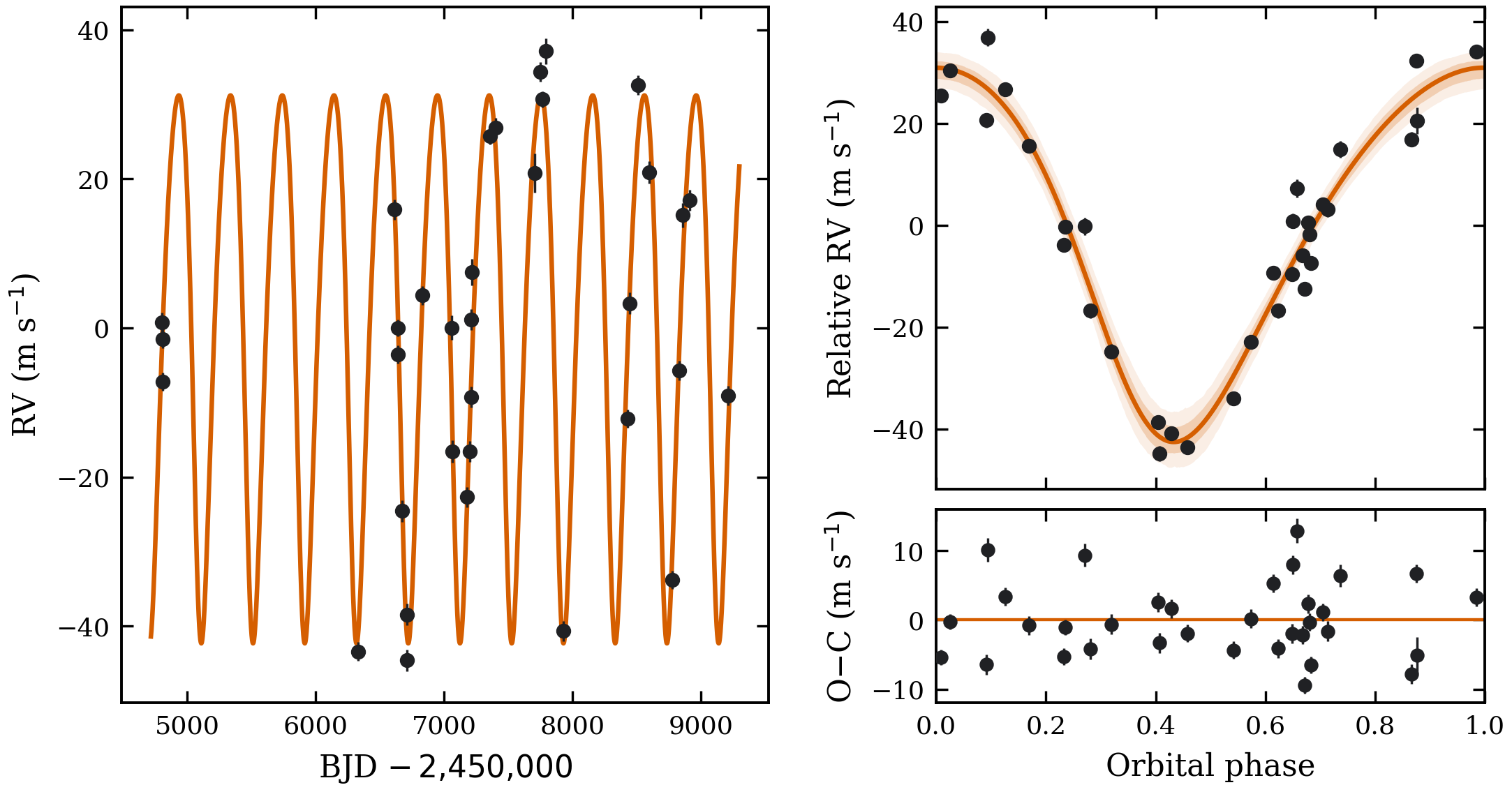}
    \caption{HIRES radial velocities of HD~85488. Panels and shading follow Fig.~\ref{fig:HD165109_orbit}.}
\label{fig:HIP48411_orbit}
\end{figure}

HD~85488, also known as HIP~48411 and GJ~371, was observed with
HIRES at 34 epochs spanning 12 years. The RVs show a strong signal with
\(P=402.59^{+0.90}_{-0.83}\)~d and
\(K=36.8^{+1.7}_{-1.8}\)~m~s\(^{-1}\)
(see Figs.~\ref{fig:all_systems_gls} and
\ref{fig:HIP48411_orbit}). The Keplerian model is favored
over a constant-velocity model by \(\Delta\mathrm{BIC}=81.9\), and the
RV periodogram gives a global \(\mathrm{FAP}<10^{-4}\). Although the
period is relatively close to one year, direct comparisons and injection
tests strongly favor the 403-d signal over the annual aliases. The
closest tested aliases are disfavored by
\(\Delta\ln\mathcal{L}>33\).
The full eccentric search independently selects the 403-d orbit, with the
next period disfavored by \(\Delta\mathrm{BIC}=71.8\). The residual
periodogram has a global FAP of 0.359 and contains no significant signals.

The orbit is moderately eccentric, with
\(e=0.197^{+0.038}_{-0.041}\). The eccentric model is preferred over a
circular orbit by \(\Delta\mathrm{BIC}=16.2\), indicating that the
eccentricity is required to model the observations. The fitted RV jitter
is \(5.69^{+0.94}_{-0.71}\)~m~s\(^{-1}\).

The observations cover nearly 11 orbital cycles. Independent fits to
the two halves of the time series give consistent semi-amplitudes of
\(36.3\pm2.1\) and \(36.5\pm2.5\)~m~s\(^{-1}\), respectively.
The signal also remains strongly preferred after removing any individual
epoch or observing season. A fit to the first 24 measurements correctly
predicts the following ten measurements, providing an additional test
of the temporal coherence of the signal.

HD~85488 shows a long-term variation in its $S$ index, together with weak
raw correlations between RV and the activity indicators. These
correlations weaken after accounting for time and disappear after
subtracting the Keplerian model. Including linear $S$ index or
H\(\alpha\) terms in the RV model changes \(K\) by at most 3.0\%, and
neither indicator contains a coherent signal at the orbital period.
We therefore find no evidence that stellar activity can explain the
403-d RV variation.

The available TESS cadences cover 67.3\% of the predicted central
transit times drawn from the RV posterior. To quantify the sensitivity within
this covered fraction, we injected central \(1\,R_{\rm Jup}\) transits into
the observed light curves at the predicted conjunction times and repeated the
transit search. Such events would have been recovered when they occurred
within the adequately observed intervals, but no transit is present. We can exclude a central Jupiter-sized transit for 67.3\% of the RV
ephemeris posterior. Transits outside the intervals covered by TESS cannot be excluded.

Adopting \(M_\star=0.725\pm0.056\,M_\odot\), the orbital solution implies
\(M_{\rm p}\sin i=1.053^{+0.074}_{-0.074}\,M_{\rm Jup}\) and
\(a=0.959^{+0.024}_{-0.025}\)~au. We therefore identify the signal as
the new giant planet HD~85488~b.

\subsection{HD 223869}
\label{subsec:hd223869}

\begin{figure}
    \centering
    \includegraphics[width=\hsize]{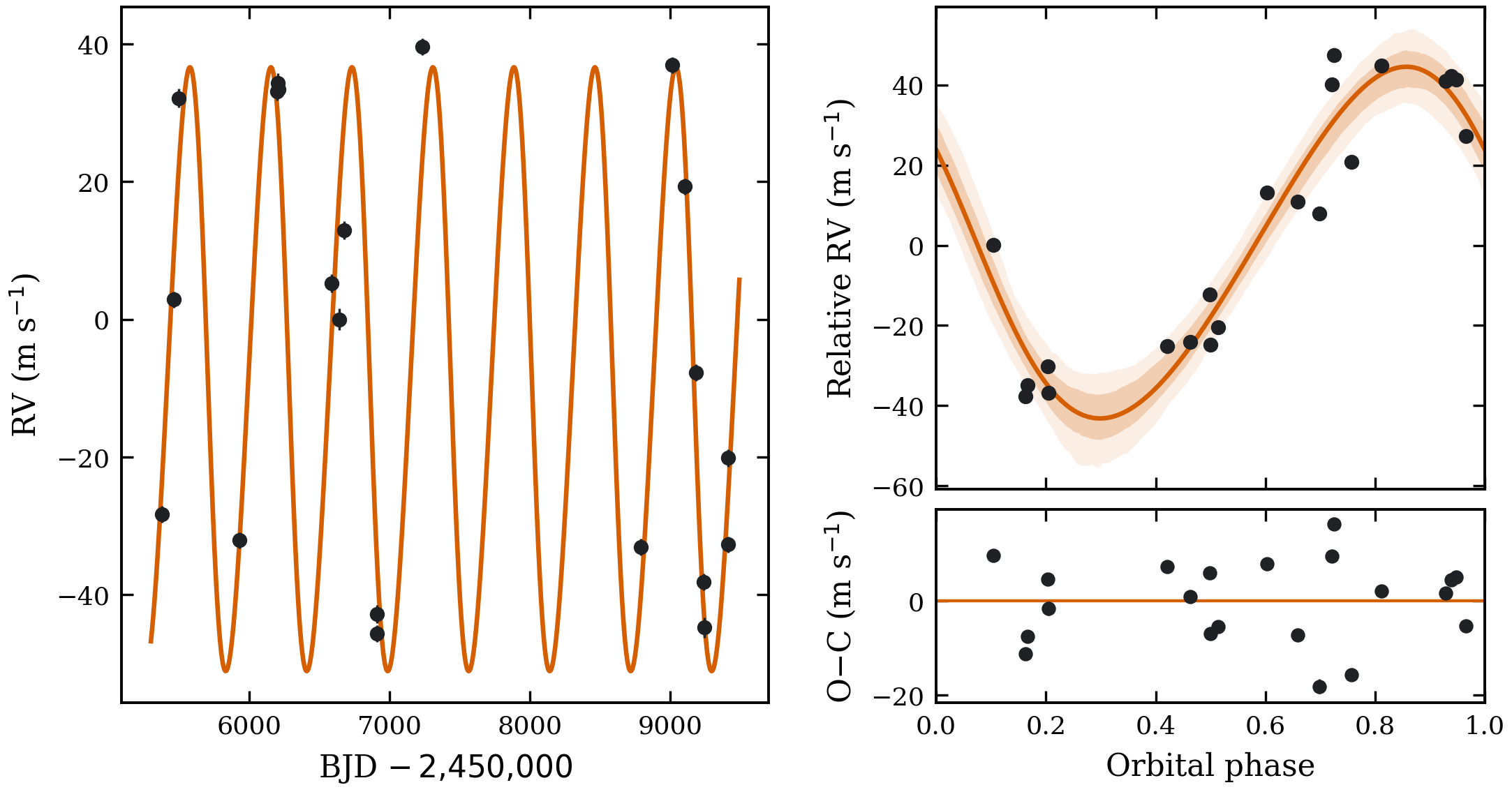}
    \caption{HIRES radial velocities of HD~223869. Panels and shading follow Fig.~\ref{fig:HD165109_orbit}.}
\label{fig:HD223869_orbit}
\end{figure}

HD~223869 was observed with HIRES at 21 epochs spanning 11 years. The
expanded RV series favors a signal with
\(P=576.7^{+2.9}_{-2.8}\)~d,
\(K=43.9^{+3.7}_{-3.6}\)~m~s\(^{-1}\), and
\(e=0.136^{+0.080}_{-0.076}\)
(see Figs.~\ref{fig:all_systems_gls} and
\ref{fig:HD223869_orbit}). The Keplerian model is favored over a
constant-velocity model by \(\Delta\mathrm{BIC}=38.15\). The raw RV
periodogram has a global FAP of \(4.0\times10^{-4}\).

The broad-period posterior places 99.99\% of its probability in the
adopted 577-d period, and the next independent Keplerian mode is
worse by \(\Delta\mathrm{BIC}=28.03\). The eccentric model has moderately
higher Bayesian evidence than the circular model,
\(\Delta\ln Z=1.69\), whereas the BIC differs by only 0.28 in favor of
the circular model. We therefore adopt the eccentric posterior for the
reported orbital parameters, but do not regard the eccentricity
as securely detected. Its 95\% upper limit is \(e<0.268\).

\citet{Luhn2020} identified a Doppler signal using the first 14
measurements and reported a Keplerian solution with \(P=567.89\)~d,
\(K=84.93\)~m~s\(^{-1}\), and \(e=0.535\), but did not analyze or validate a planetary companion.
The additional measurements
provide an out-of-sample test of the signal and substantially improve
the phase coverage. They preserve the same period but favor a
lower-amplitude and less eccentric orbit. The earlier point solution gives a root-mean-square (RMS) residual of
\(50.8\)~m~s\(^{-1}\) for the new measurements when propagated without
refitting.

The revised signal remains present after removing any individual epoch
or observing season, and the early and late measurements give consistent
orbital phases. The residual periodogram contains no significant
additional signal, with a global FAP of 0.343. Neither the $S$ index nor
H\(\alpha\) contains significant power at the orbital period. Adding an
$S$ index term changes the fitted semi-amplitude by less than
3~m~s\(^{-1}\) and does not improve the predictive performance of the
model. The available TESS light curves are photometrically quiet and show
no stable rotation period that could explain the RV signal, although
their short duration does not allow the 577-d period to be tested
directly.

Adopting \(M_\star=1.247\pm0.110\,M_\odot\), we infer
\(M_{\rm p}\sin i=2.05^{+0.22}_{-0.21}\,M_{\rm Jup}\) and
\(a=1.460^{+0.042}_{-0.044}\)~au. The additional measurements therefore
validate the persistence of the previously reported signal while
materially revising its orbit. We classify the companion as the planet
HD~223869~b.

\subsection{HD 61995}
\label{subsec:hd61995}

\begin{figure}
    \centering
    \includegraphics[width=\hsize]{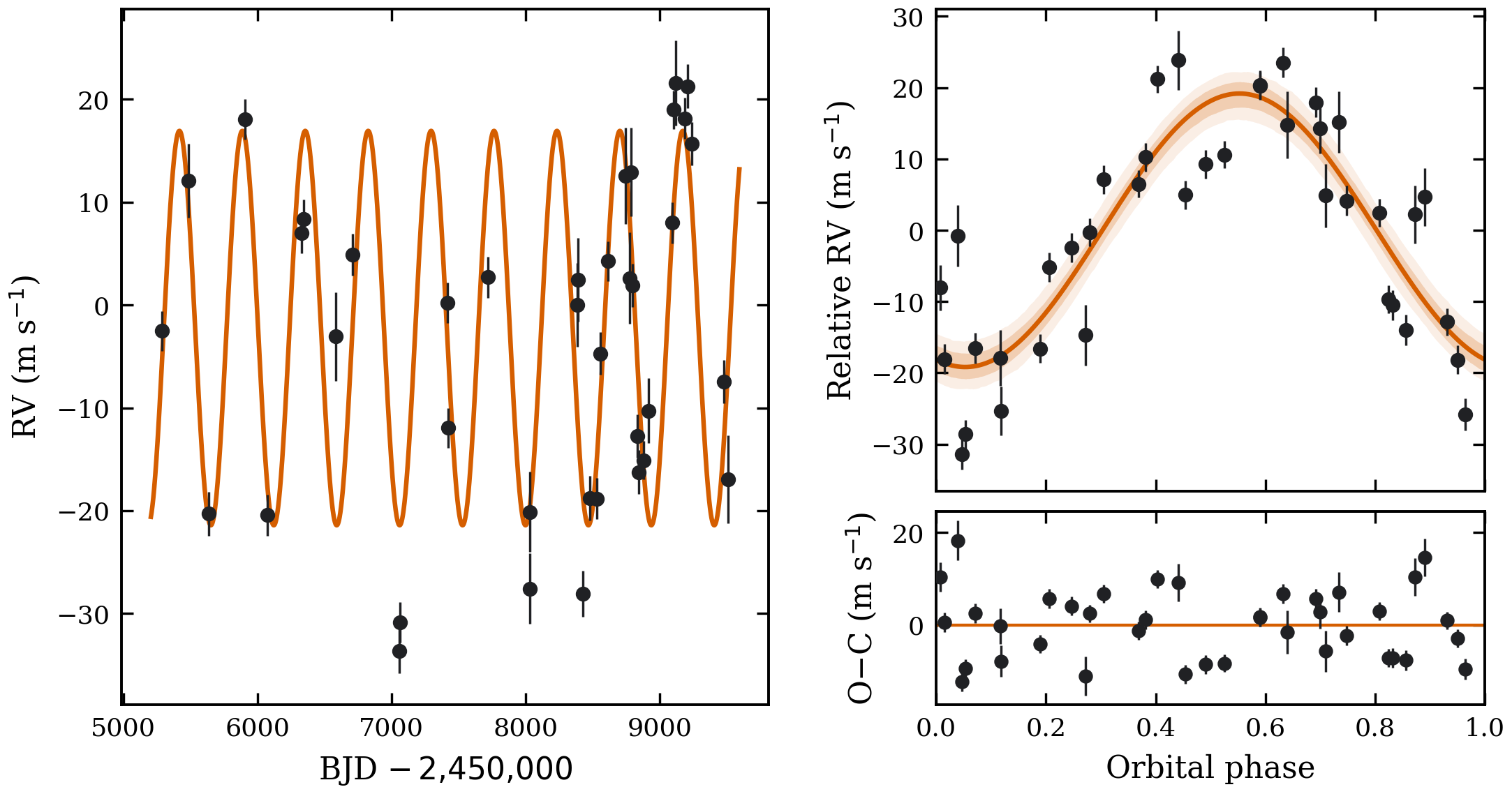}
    \caption{HIRES radial velocities of HD~61995. Panels and shading follow Fig.~\ref{fig:HD165109_orbit}.}
\label{fig:HD61995_orbit}
\end{figure}

HD~61995 has 39 HIRES measurements spanning 11.5 years, corresponding
to approximately nine orbital cycles. The RVs are well described by a
circular orbit with
\(P=469.3^{+2.9}_{-2.6}\)~d and
\(K=19.2^{+1.7}_{-1.8}\)~m~s\(^{-1}\)
(Fig.~\ref{fig:HD61995_orbit}). The circular model is favored over a
constant-velocity model by \(\Delta\mathrm{BIC}=47.1\), and the RV
periodogram has a global FAP below \(10^{-4}\). The broad-period posterior
places all its probability in the 469-d period. The residual periodogram peaks are insignificant, with a global FAP of 0.374.

The circular model is favored over the eccentric model by
\(\Delta\ln Z=1.51\). A separate eccentric fit gives a one-sided 95\%
upper limit of \(e<0.190\), and we therefore adopt the circular solution.
The fitted jitter is
\(7.2^{+1.1}_{-0.91}\)~m~s\(^{-1}\).

The signal remains stable when individual measurements or observing seasons
are removed, and fits to the earlier measurements predict the later RVs
without adjusting the orbital phase. The eccentric-sensitive search also reveals a competing peak near 200.74~d.
To test whether this could be the true period and the 469-d signal its sampling
alias, we generated 2000 data sets from the best-fitting 200-d model at the
actual observing times, including the measurement uncertainties and fitted
jitter, and refitted both period ranges. None reproduced a preference for
469~d as strong as that observed in the real data, where the 469-d model is
favored by \(\Delta\mathrm{BIC}=36.17\). A two-Keplerian model is also not
favored, so we interpret the 200-d peak as a sampling alias rather than an
additional signal.

\citet{Luhn2020} identified the same Doppler signal from 15 measurements,
reporting \(P=476.155\)~d, \(K=20.13\)~m~s\(^{-1}\), and \(e=0.219\).
The period and amplitude agree with the expanded solution, while the larger
data set shows that the eccentricity is not required. The additional epochs
provide substantially better phase coverage, reject the principal competing
period, and establish the temporal coherence of the signal.

The $S$ index shows a marginal raw correlation with RV, but contains no
significant periodicity at 469~d, and the correlation disappears after
subtracting the Keplerian model. Adding either the $S$ index or H\(\alpha\)
to the RV fit changes \(K\) by less than 1\%. The available TESS observations
show low photometric variability and no stable rotation signal related to the
RV period. They do not provide sufficient coverage of the predicted
conjunction windows to exclude transits.

Adopting \(M_\star=1.38\pm0.13\,M_\odot\), the orbit implies
\(M_{\rm p}\sin i=0.91^{+0.10}_{-0.10}\,M_{\rm Jup}\) and
\(a=1.316^{+0.040}_{-0.043}\)~au. We therefore identify the companion
as the planet HD~61995~b.

\subsection{HD 25311}
\label{subsubsec:hd25311}

\begin{figure}
    \centering
    \includegraphics[width=\hsize]{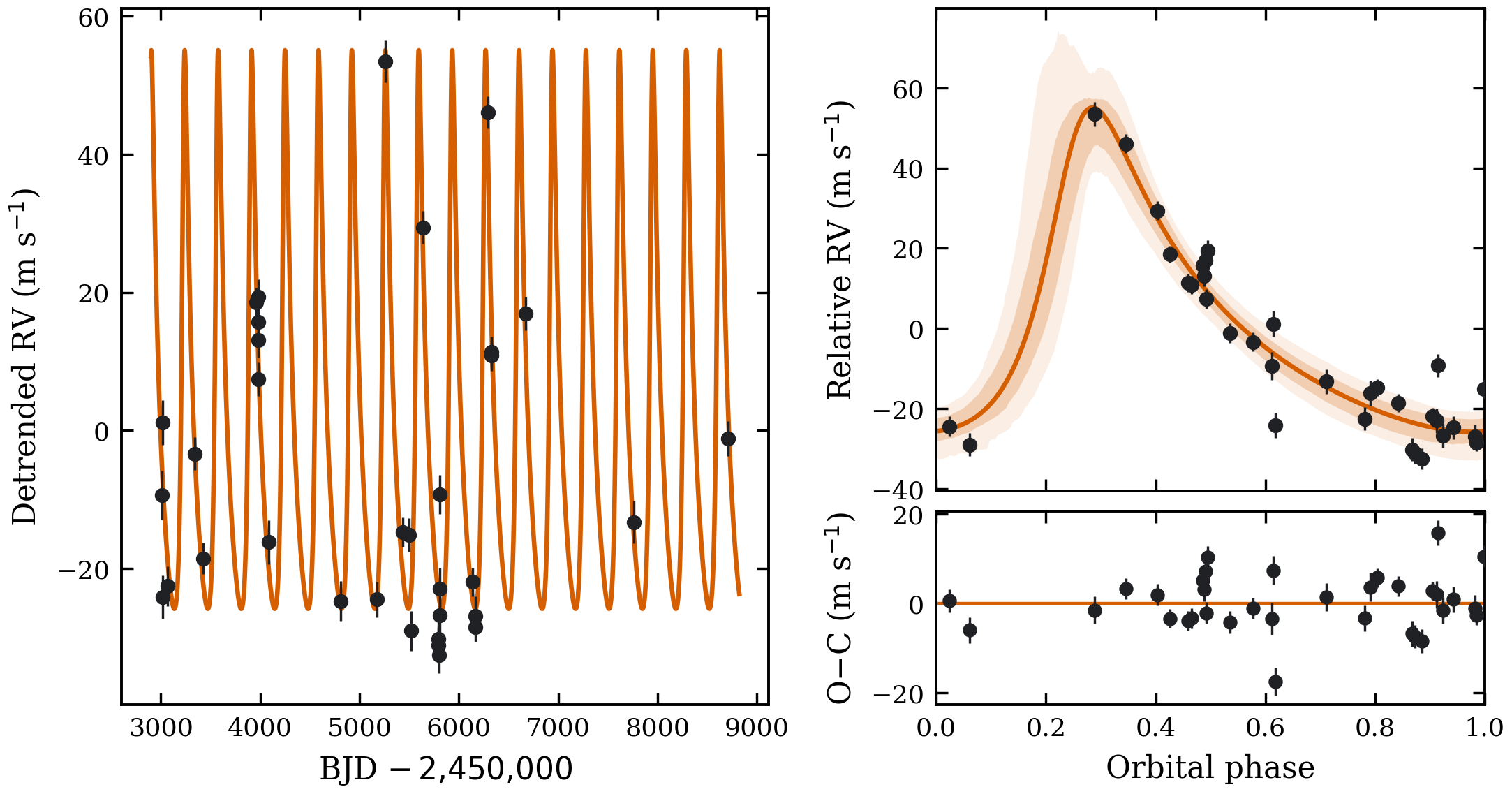}
    \caption{HIRES radial velocities of HD~25311 after subtraction of the fitted linear trend. Panels and shading follow Fig.~\ref{fig:HD165109_orbit}.}
\label{fig:HD25311_orbit}
\end{figure}

HD~25311 has 34 HIRES measurements spanning 15.5 years. The velocities contain
a long-term acceleration and a shorter periodic signal
(Figs.~\ref{fig:all_systems_gls} and \ref{fig:HD25311_orbit}). Modeling the
acceleration as linear, we obtain
\(P=336.5^{+1.7}_{-1.6}\)~d,
\(K=40.5^{+5.1}_{-3.6}\)~m~s\(^{-1}\), and
\(e=0.460^{+0.081}_{-0.071}\). The fitted acceleration is
\(6.99^{+0.70}_{-0.69}\)~m~s\(^{-1}\)~yr\(^{-1}\).

The eccentric Keplerian-plus-trend model is preferred over a trend alone by
\(\Delta\mathrm{BIC}=71.1\). The trend-aware period search gives a global
\(\mathrm{FAP}<10^{-4}\), and an eccentric orbit is favored over a circular
one by \(\Delta\mathrm{BIC}=26.9\).
The full eccentric search disfavors the 71.97-d alias by
\(\Delta\mathrm{BIC}=61.4\). After subtracting the Keplerian and linear
acceleration, the residual periodogram has a global FAP of 0.735 and contains
no significant additional signal.

The orbital phase coverage of HD~25311 is sparse near the RV maximum (Fig.~\ref{fig:HD25311_orbit}), potentially leaving the solution sensitive to individual measurements or alternative periods. We therefore repeated the fits after removing individual epochs and observing seasons, recovering periods of 335.2--337.2~d with $\Delta\mathrm{BIC}>48$ in favor of the selected orbital solution. Alternative harmonics and aliases are disfavored by $\Delta\mathrm{BIC}>54$. Removing both measurements near the RV maximum still recovers a 334.5-d signal ($\Delta\mathrm{BIC}=51.5$), although the fitted eccentricity and amplitude change. The period is therefore robust, while the orbital shape remains less well constrained.

The public catalog of \citet{Butler2017} identified an automated candidate
near 337.6~d, but did not validate it or present HD~25311 as an established
planetary system. \citet{Luhn2020} later discussed an unresolved feature near
70~d and did not claim a planet. Our analysis shows that this shorter period
is the fourth-order annual alias of the 336-d signal. In the first 27 epochs,
the 337-d solution already outperforms the 72-d solution by
\(\Delta\mathrm{BIC}=16.0\). When its parameters are frozen without refitting,
the 337-d model predicts the seven later observations with an RMS of
6.2~m~s\(^{-1}\), compared with 32.2~m~s\(^{-1}\) for the 72-d model.

To determine which peak represents the true period, we simulated both signals
using the actual observing cadence and repeated the period search. A true
336-d signal was recovered near 336~d in all 2000 trials and never near
70~d, whereas a true 70-d signal produced a dominant 336-d peak in only
4.3\% of the trials. This strong asymmetry identifies 336~d as the orbital
period and the 70-d feature as its annual alias.
The extended time series therefore resolves the historical ambiguity and validates the planetary orbital period.

Four observations were obtained before the 2004 HIRES detector upgrade \citep[see][]{Butler2017, TalOr2019}. A fit
with separate pre- and post-upgrade velocity offsets gives orbital parameters
consistent with the adopted solution, and the additional offset is not
preferred by the BIC. More importantly, the 30 post-upgrade measurements alone
recover \(P=337.15\)~d and \(K=39.85\)~m~s\(^{-1}\), and favor the orbital
model over a trend alone by \(\Delta\mathrm{BIC}=71.8\). Within this subset,
the 70-d solution is worse than the 336-d solution by
\(\Delta\mathrm{BIC}=64.7\). The 336-d signal therefore does not depend on the early detector configuration.

Neither the $S$ index nor H\(\alpha\) contains significant power at 336~d.
Including either indicator in the RV model changes \(K\) by less than
0.3~m~s\(^{-1}\) and worsens the BIC. TESS covers less than 2\% of the
posterior transit windows.

The long-term acceleration is probably astrophysical. HD~25311 has a
significant proper-motion anomaly and \textit{Gaia} astrometric excess noise,
although an outer orbit is not yet determined.
\citet{Dalba2021} also resolved a faint source at
\(0.6954\pm0.0013\)~arcsec, corresponding to a projected separation of about
73~au, if it is indeed associated with HD~25311. Its contrast,
\(\Delta m=6.16\) at 832~nm and an estimated \(\Delta V>9\), makes significant spectral contamination implausible.
If bound, the source could explain the long-term trend, but its orbit and mass
remain unconstrained; we therefore model it as a linear acceleration.

Adopting \(M_{\star}=1.307\pm0.090\,M_{\odot}\), the inner orbit corresponds to
\(M_{\rm p}\sin i=1.46^{+0.16}_{-0.13}\,M_{\rm Jup}\) and
\(a=1.036^{+0.023}_{-0.024}\)~au. Despite the unresolved acceleration, the 336-d signal remains significant and temporally coherent, is robust to the detector-upgrade test, and is decisively preferred over the 70-d alias. We therefore identify the inner companion as the planet HD~25311~b. Continued RV
and astrometric monitoring will be required to determine the full architecture
of the system.

\subsection{HD 31423}
\label{subsubsec:hd31423}

\begin{figure}
    \centering
    \includegraphics[width=\hsize]{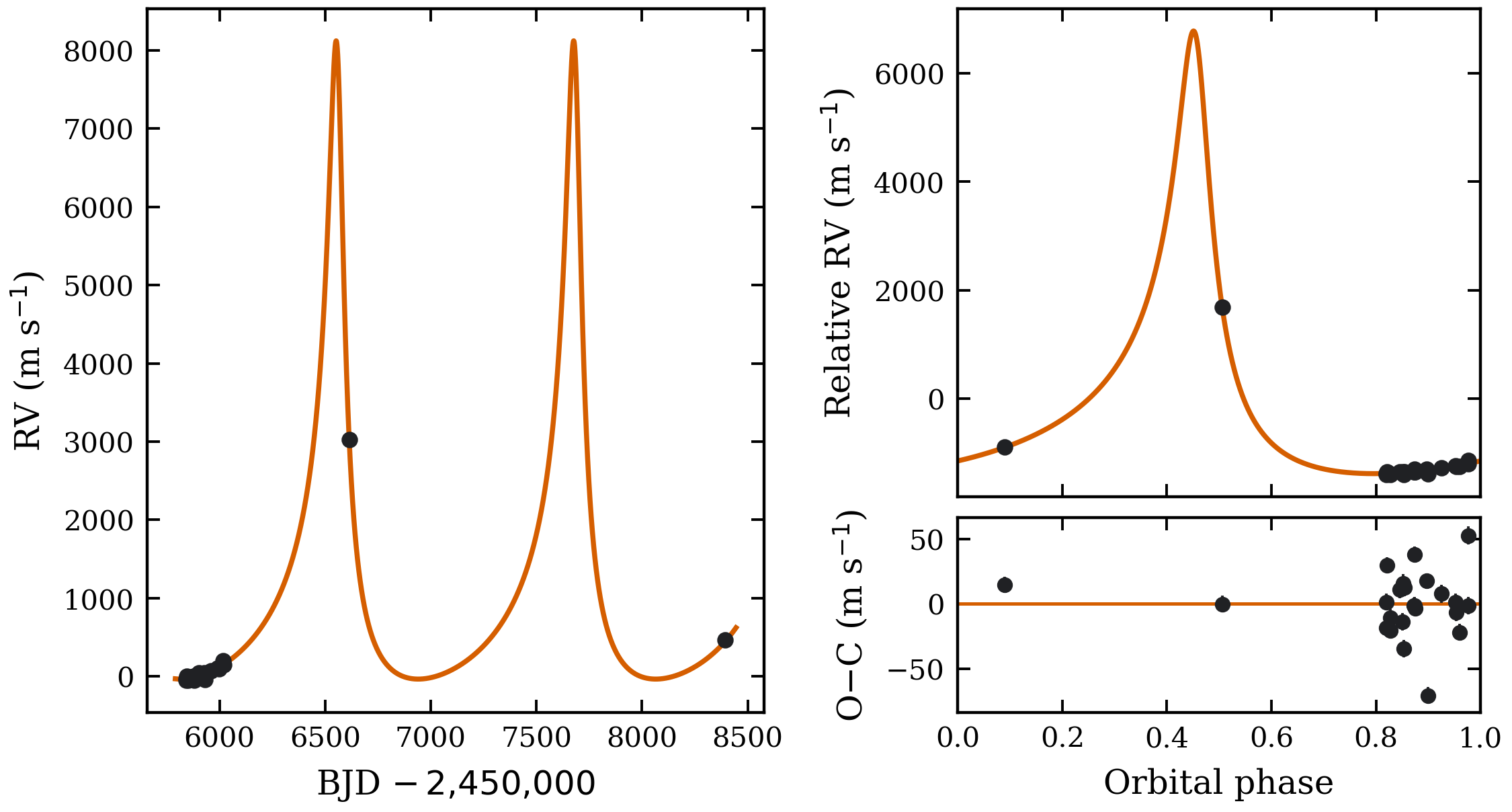}
    \caption{HIRES radial velocities of HD~31423 and joint HIRES--\textit{Gaia} DR4
model at the posterior maximum. The left panel shows the time series.
The right panels show the phase-folded velocities after subtraction of
the RV offset (top) and the residuals (bottom). Error bars show the
internal HIRES uncertainties.}
\label{fig:HD31423_orbit}
\end{figure}

Unlike the five planetary systems, HD~31423 shows an RV range of
3.08~km~s\(^{-1}\) across 24 HIRES measurements, establishing the presence of
a massive companion (Fig.~\ref{fig:HD31423_orbit}). However, 22 of these
measurements were obtained within only 178~d, followed by one epoch in 2013
and another in 2018. The data therefore reveal strong curvature and orbital
turnover, but do not sample the orbit well enough to determine a unique
HIRES-based period.

The original circular search returned a period near 774~d, but this is a
local solution rather than a measured orbit. The full eccentric search also
fails to identify a unique period. Its nominal best fit has
\(P=280.2\)~d and \(e=0.945\), but solutions near 553, 468, 1656, and
1053~d lie within \(\Delta\mathrm{BIC}=1.9\). The preferred eccentricity
also approaches the imposed upper boundary in several of these fits. A cubic
time model has \(\mathrm{BIC}=236.3\), lower by 7.1 than even the best
Keplerian solution. After subtracting this cubic model, the residual
periodogram has a global FAP of 0.529. Thus the apparent 774-d periodicity does not uniquely identify the orbit.

\citet{Luhn2020} recognized the large RV variation in this system but concluded that the observations available at the time did not constrain an orbit. For the purpose of estimating the stellar RV jitter, they excluded the isolated 2013 measurement and removed a linear trend. They also reported a formal Keplerian point solution with \(P=924.87\)~d, \(e=0.990\), and \(K=64.0\)~km\,s\(^{-1}\). The extreme eccentricity reflects the leverage of the single high-velocity epoch rather than a well-sampled orbit. When propagated to the later 2018 measurement, this solution misses the observed velocity by approximately \(1.28\)~km\,s\(^{-1}\). The extended HIRES data establish orbital turnover and rule out the previously reported extreme-eccentricity solution.

\textit{Gaia} DR4 provides an astrometric orbit for HD~31423,
with $P=1123.8\pm2.0$~d and $e=0.681\pm0.010$.
We jointly fitted the 24 HIRES velocities and the \textit{Gaia}
astrometric solution with \texttt{emcee} \citep{ForemanMackey2013},
using a Gaussian likelihood with the full covariance of the relevant
catalog parameters
\citep[see also][]{Unger2023}. We used only the astrometry from
\textit{Gaia}, as the combined astrometric and spectroscopic solution
failed the DR4 goodness-of-fit test.

The joint fit gives $P=1124.26\pm0.97$~d,
$K=4.075\pm0.066$~km\,s$^{-1}$, $e=0.6862^{+0.0069}_{-0.0070}$,
and $i=115.13^{+0.32}_{-0.31}$~deg (Fig.~\ref{fig:HD31423_orbit}).
Omitting either of the two isolated measurements changes the
best-fitting period by less than 0.1~d. Adopting
$M_1=1.454\pm0.207\,M_\odot$ and assuming negligible companion
light, we obtain $M_2=0.226^{+0.020}_{-0.021}\,M_\odot$.
We find a higher eccentricity than in the joint fit with \textit{Gaia} DR3 ($e=0.518\pm0.017$), while the companion
mass remains essentially unchanged.

\section{Discussion}
\label{sec:dis}

We establish five planetary companions from the Keck/HIRES archive. Earlier
analyses of shorter time series had noted RV signals in HD~61995, HD~223869,
and HD~25311, but did not subject them to a dedicated planetary analysis or
validation. The additional measurements and tests presented here resolve the
earlier ambiguities and yield robust orbital solutions. We also show that the
large RV variation of HD~31423 arises from a massive, probably stellar
companion.

\subsection{Additional checks}
\label{sec:additional_checks}

To test whether fixing the jitter in the GLS periodograms
affected the detections, we computed additional likelihood periodograms for
the five planetary systems using a Gaussian likelihood and optimized the jitter independently in the
null and signal models. The likelihood included the variance
normalization term, and global FAPs were estimated from
10\,000 permutations of the standardized null-model residuals.
All five searches recovered the adopted periods.
For HD~223869, five permutations exceeded the observed peak,
giving a global FAP of $6.0\times10^{-4}$.
The other four systems had no exceedances, corresponding to
a FAP of $1.0\times10^{-4}$ at the simulation limit.

We also compared the \textit{Gaia} DR2 and DR3 proper motions
of all six systems using the calibrated \textit{Gaia} DR2, DR3, and \textit{Hipparcos} catalog (G23H)
\citep{Thompson2026}, accounting for the correlation between
the two releases.
We used the standard covariance-weighted proper-motion
difference statistic \citep[cf. Eq.~10 of][]{Lindegren2016},
evaluated with the G23H covariance model,
\[
Q=\Delta\boldsymbol{\mu}^{\mathsf T}
C_\Delta^{-1}\Delta\boldsymbol{\mu},
\]
where $\Delta\boldsymbol{\mu}=
\boldsymbol{\mu}_{\rm DR3}-\boldsymbol{\mu}_{\rm DR2}$
and $C_\Delta$ is its covariance matrix, including the
catalog's approximate inter-release correlation.
We find no significant differences for
the five planetary hosts ($Q=0.015$--$1.70$,
$p=0.43$--$0.99$), where $Q$ follows a $\chi^2$ distribution
with two degrees of freedom under the null hypothesis.
In contrast, HD~31423 shows a significant difference
($Q=49.88$, $p=1.5\times10^{-11}$), consistent with its
massive companion.

\subsection{Consistency with earlier HIRES reductions}
\label{sec:discussion_catalogs}

Because this work relies on the updated HIRES RVs of \citet{Teklu2025}, we examined whether the detected signals are sensitive to the adopted velocity reduction. We therefore compared the \citet{Teklu2025} RVs with the earlier public releases of \citet{Butler2017} and \citet{TalOr2019}. We matched measurements taken at the same BJD and then examined the velocity differences and repeated a blind period search in each older catalog, without using the periods from the present analysis to choose the strongest peak.

The reductions agree closely at the matched epochs. Across the six targets, 99 measurements of \citet{TalOr2019} have counterparts in the current catalog. The epoch-weighted RMS of the differences is 1.19~\(\mathrm{m\,s^{-1}}\). For the five planetary systems, the largest sinusoidal semi-amplitude found in the catalog differences at the adopted orbital period is 1.11~\(\mathrm{m\,s^{-1}}\), or $\sim5$\% of the corresponding RV semi-amplitude. No candidate-period term is favored in the catalog differences by the BIC. The correction applied within the current catalog is even smaller: its largest periodic contribution among the five planetary signals is 0.44~\(\mathrm{m\,s^{-1}}\), or $\sim1$\% of the measured signal. The observed signals, with semi-amplitudes of roughly 19--44~\(\mathrm{m\,s^{-1}}\), are therefore much larger than the changes between catalog versions.

Not all five planetary signals are recovered in blind searches of the earlier catalogs. HD~165109 and HD~25311 are recovered without prior knowledge of their periods. HD~25311 is especially clear in both older catalogs \((\mathrm{FAP}<10^{-4})\), while HD~165109 is strongest in the time series of \citet{TalOr2019} \((\mathrm{FAP}=0.0035)\). For HD~85488, both catalogs recover the same broad 400-d period range, with global FAPs of 0.0093 and 0.0077, although the exact period remains sensitive to individual epochs. HD~61995 and HD~223869 do not pass a blind, look-elsewhere-corrected detection threshold in the older public series. This is not a disagreement between reductions: the overlapping velocities follow the same waveform, but the older series contain only 9--12 measurements and have weaker phase coverage. In these two cases, the expanded time series supplies the evidence needed to establish the signal. The older HD~31423 velocities already show highly significant long-term variability, but their baseline covers less than one orbit and cannot determine its period. We therefore find no evidence that the candidate signals were introduced by the updated catalog or by its RV correction.

\subsection{Astrophysical implications}
\label{sec:astrophysics}

\begin{figure}
    \includegraphics[width=\hsize]{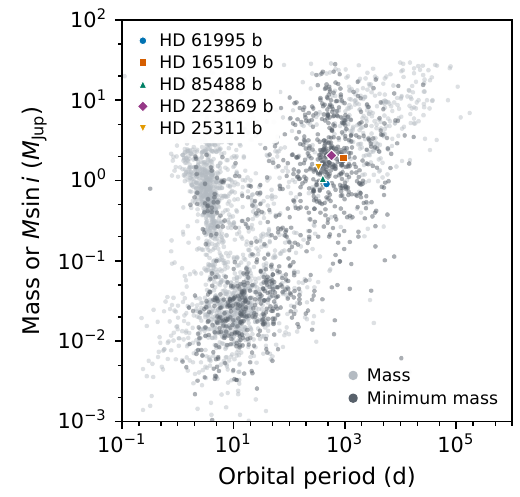}
    \caption{Mass--period distribution of confirmed planets in the NASA Exoplanet Archive
\citep{christiansen2025}. Light and dark gray points indicate masses and
minimum masses, respectively. Colored symbols show $M_{\rm p}\sin i$ for
the five planets reported here.}
\label{fig:mass_period}
\end{figure}

Figure~\ref{fig:mass_period} places the five planets in the context of the known exoplanet population. They occupy a relatively narrow region of mass--period space, with minimum masses ranging from approximately \(0.9\) to
\(2.1\,M_{\rm Jup}\), their periods from 337 to 939~d, and their semimajor
axes from 0.96 to 2.07~au. Their most distinctive properties instead arise from the evolutionary states of their host stars and, in the case of HD~25311, from evidence for an additional outer companion.

Three of the planetary companions, HD~61995~b, HD~165109~b, and HD~223869~b, orbit evolved stars with radii of \(4.4\)--\(4.9\,R_{\odot}\). Their semimajor axes are 1.32, 2.07, and 1.46~au, respectively, corresponding to \(a/R_{\star}=61\)--91. They are therefore too distant for strong present-day tidal interaction, while their orbital separations are consistent with the wider-orbit planet population expected to survive the early stages of post-main-sequence evolution \citep[e.g.,][]{Villaver2009,Kunitomo2011}. The relative absence of close-in planets around giant stars is commonly attributed, at least in part, to tidal orbital decay and engulfment during post-main-sequence evolution \citep{Villaver2009}. Surveys of evolved stars have also shown that the occurrence of giant planets depends on both stellar mass and metallicity, although the uncertainties in giant-star masses and survey selection functions remain important \citep{Johnson2010, Reffert2015}.

An earlier point solution of HD~223869~b by
\citet{Luhn2020} had \(K\approx85\)~m~s\(^{-1}\) and \(e=0.535\),
whereas the expanded data give
\(K=43.9^{+3.7}_{-3.6}\)~m~s\(^{-1}\) and
\(e=0.136^{+0.080}_{-0.076}\), with a one-sided 95\% upper limit of
\(e<0.268\). Although the eccentricity is not securely detected,
the new measurements clearly exclude the previously reported
high-amplitude, highly eccentric point solution. HD~223869~b is
therefore better described as an approximately
\(2.1\,M_{\rm Jup}\), long-period giant planet. This system illustrates
how additional epochs can establish the planetary interpretation of a
previously tentative Doppler signal while also materially changing its
inferred physical properties.

HD~25311 is potentially the most dynamically interesting system. Under the
one-planet plus linear-trend model, the inner planet has
\(e=0.460^{+0.081}_{-0.071}\) and moves between approximately 0.56 and
1.51~au. The system also shows a long-term RV acceleration and an independent
proper-motion anomaly, both of which support the presence of an additional
outer companion. The faint source resolved by \citet{Dalba2021}, at a projected
separation of approximately 73~au if physically associated, is one possible
source of this acceleration, although common proper motion has not yet been
established.

Giant planets in systems with outer companions have been found
to have higher eccentricities on average than apparently single planets,
suggesting that long-term dynamical interactions can influence their orbits
\citep{Naoz2016}. Such an interpretation is plausible for HD~25311, but
cannot yet be tested because the period, mass, and inclination of the outer
companion are unknown. Continued RV monitoring and astrometric constraints
will be needed before a specific excitation mechanism can be identified.

HD~85488~b is distinct from the planets around the evolved stars,
as it orbits a nearby K5 dwarf. \textit{Gaia} DR3 measures a
parallax of \(48.724\pm0.028\)~mas for HD~85488, corresponding
to a distance of \(20.524\pm0.012\)~pc \citep{GaiaDR3}.
The DR3 astrometry shows mildly elevated residuals, with
\(\mathrm{RUWE}=1.24\) and an astrometric excess noise of
\(0.147\)~mas, but provides no non-single-star solution or
significant proper-motion anomaly.

Although \textit{Gaia} DR4 provides no astrometric orbital
solutions for the five planet hosts, a joint analysis of its
epoch astrometry and the HIRES RVs may constrain the orbital
inclinations and true masses of the planets. In the case of
HD~85488~b, our RV solution predicts a minimum astrometric
semimajor axis of approximately \(65\,\mu\)as, more than twice
that of any other planetary system considered here. However,
the proximity of its 403-d orbital period to one year may lead
to degeneracies with parallax and the annual structure of the
\textit{Gaia} scanning law \citep{Holl2023}.

\section{Conclusions}
\label{sec:conclusions}

We report five planets identified in the public Keck/HIRES archive:
HD~165109~b, HD~85488~b, HD~223869~b, HD~61995~b, and HD~25311~b.
Their periods range from 337 to 939~d and their minimum masses from
approximately 0.9 to \(2.1\,M_{\rm Jup}\). The extended HIRES
series, together with the alias, temporal-coherence, predictive, and activity
tests presented here, supports a planetary interpretation for all five
systems.

We also show that the large RV variation of HD~31423 is caused by a massive, probably stellar companion. Its orbit is not uniquely determined by the HIRES measurements alone, but a joint fit with the \textit{Gaia} DR4 astrometric orbit yields a companion mass of $0.226^{+0.020}_{-0.021}\,M_\odot$.

\begin{acknowledgements}
We thank the anonymous referee for a careful reading of the manuscript and helpful comments.

This work is based on RV measurements derived from observations obtained with the HIRES spectrograph at the W. M. Keck Observatory and published in the catalogs of \citet{Teklu2025}, \citet{Butler2017}, and \citet{TalOr2019}.

Some of the data presented herein were obtained at Keck Observatory, which is a private 501(c) 3 non-profit organization operated as a scientific partnership among the California Institute of Technology, the University of California, and the National Aeronautics and Space Administration. The Observatory was made possible by the generous financial support of the W. M. Keck Foundation. The authors wish to recognize and acknowledge the very significant cultural role and reverence that the summit of Maunakea has always had within the Native Hawaiian community. We are most fortunate to have the opportunity to conduct observations from this mountain.

This paper includes data collected with the TESS mission, obtained from the MAST data archive at the Space Telescope Science Institute (STScI). Funding for US Institutions for the TESS mission is provided by the NASA Explorer Program. STScI is operated by the Association of Universities for Research in Astronomy, Inc., under NASA contract NAS5--26555. We also acknowledge the use of TESS High Level Science Products produced by the Quick-Look Pipeline at the TESS Science Office at MIT, and of the TESS-SPOC products distributed through MAST.

This work used data from the European Space Agency mission \textit{Gaia}, processed by the \textit{Gaia} Data Processing and Analysis Consortium (DPAC). Funding for DPAC has been provided by national institutions, particularly those participating in the \textit{Gaia} Multilateral Agreement.

This research made use of the NASA Exoplanet Archive, operated by the California Institute of Technology under contract with NASA as part of the NASA Exoplanet Exploration Program.

The analysis made use of \texttt{NumPy} \citep{numpy}, \texttt{SciPy} \citep{2020SciPy},
\texttt{SPARTA} \citep{SPARTA2020}, \texttt{dynesty} \citep{Speagle2020}, and
\texttt{RVSearch} \citep{Rosenthal2021}.

\end{acknowledgements}

\bibliographystyle{aa}
\bibliography{Gaia_TP}

\onecolumn
\begin{appendix}

\section[Posterior distributions]{Posterior distributions}
\label{app:posterior_distributions}

\begin{figure}[!ht]
\centering
\includegraphics[width=0.485\linewidth]{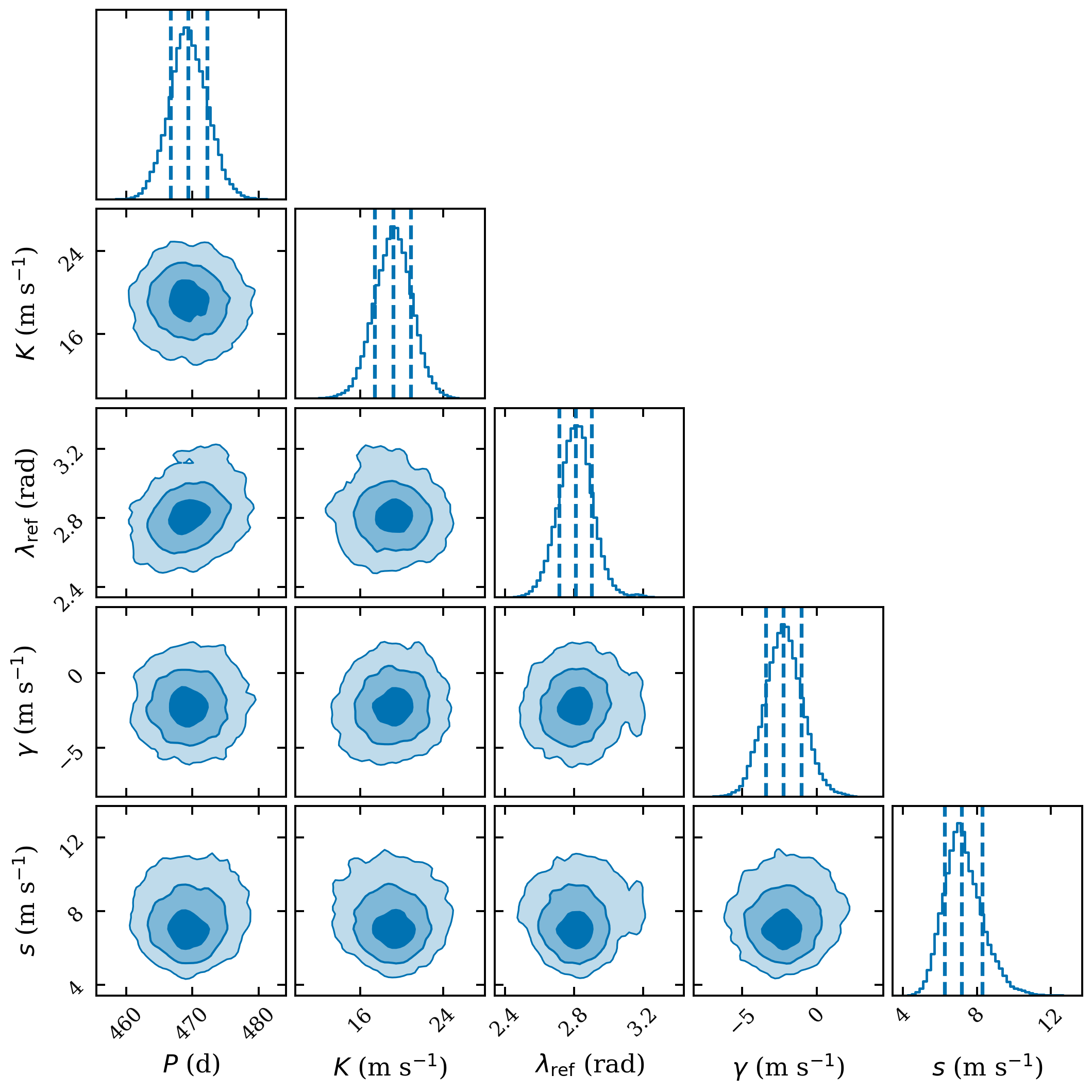}\hfill
\includegraphics[width=0.485\linewidth]{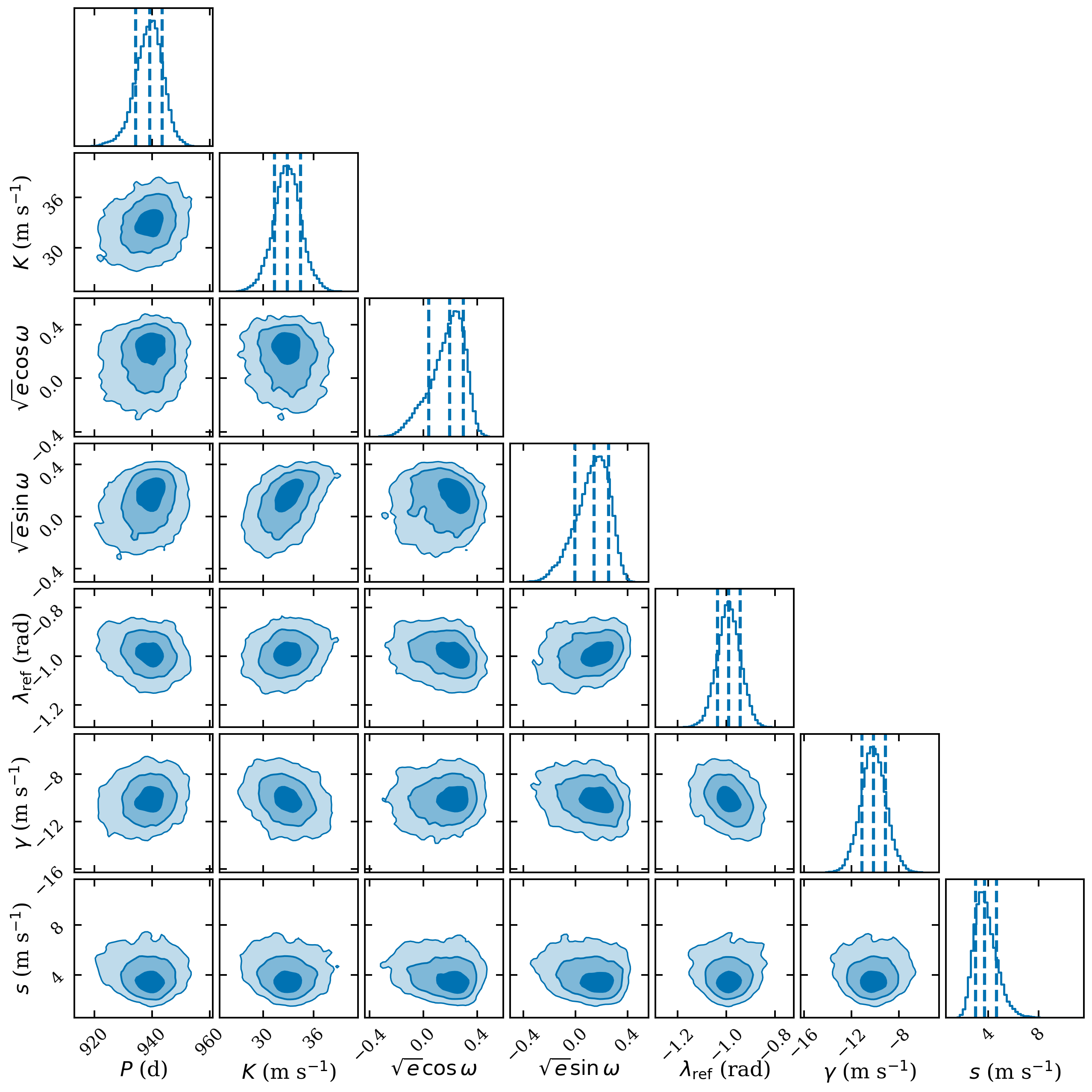}\par
\medskip
\includegraphics[width=0.495\linewidth]{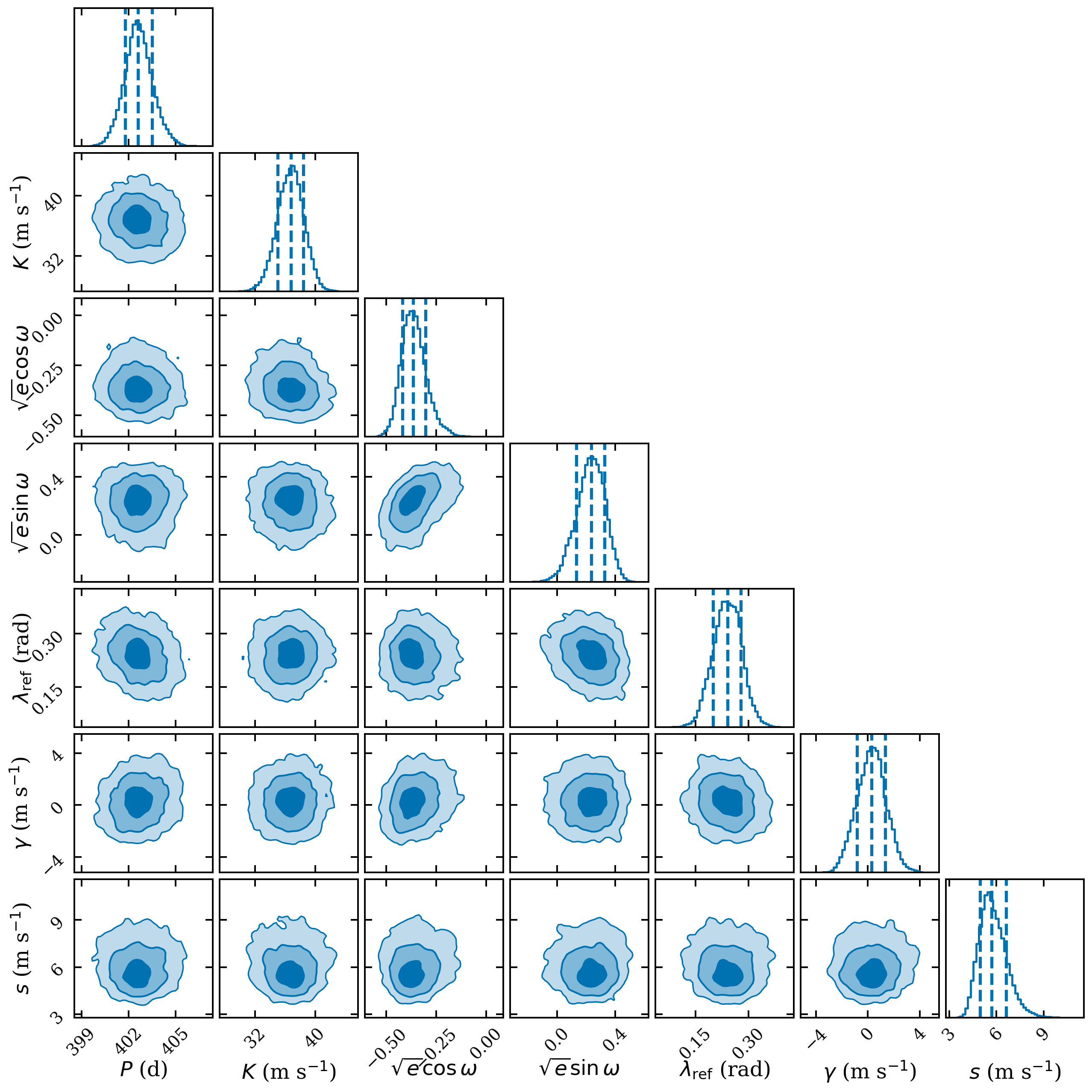}
\caption{Posterior distributions for HD~61995 (upper left), HD~165109
(upper right), and HD~85488 (bottom). The circular model for HD~61995
omits the eccentricity coordinates. Dashed lines on the diagonal mark
the 16th, 50th, and 84th percentiles. Contours enclose approximately
39.3\%, 86.5\%, and 98.9\% of the smoothed two-dimensional
posterior probability.}
\label{fig:corner_appendix_page1}
\end{figure}
\clearpage
\begin{figure}[!ht]
\centering
\includegraphics[width=0.605\linewidth]{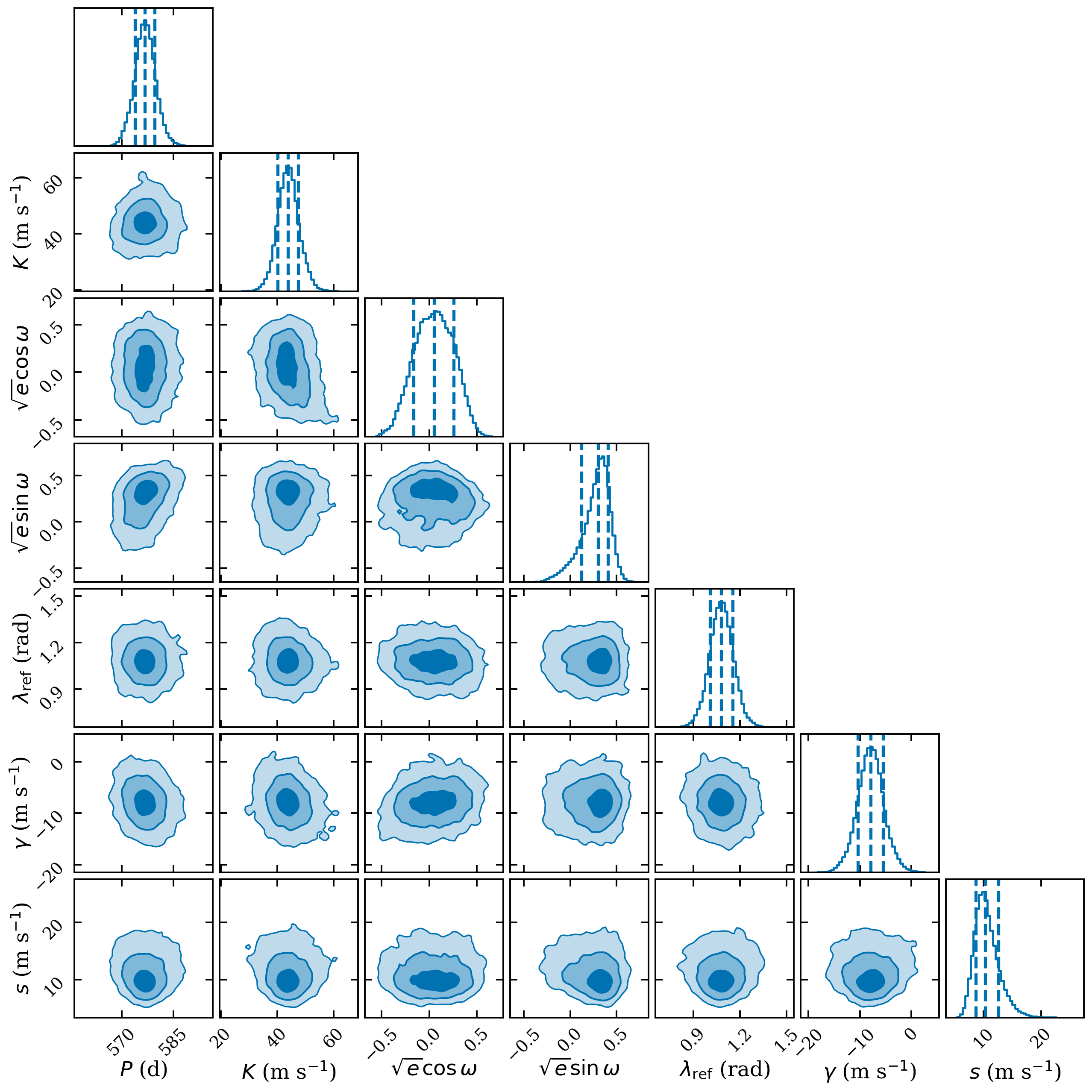}\par
\medskip
\includegraphics[width=0.645\linewidth]{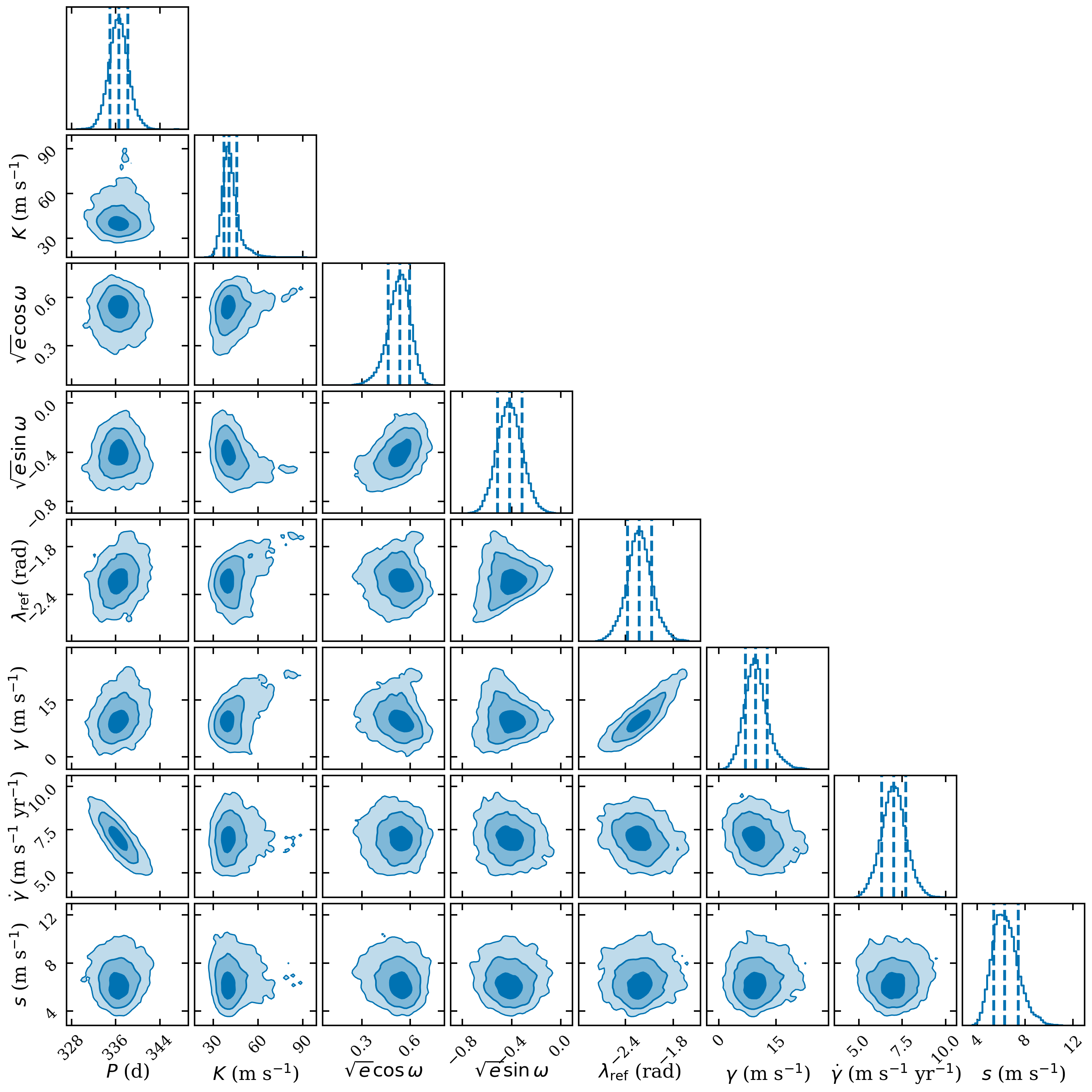}
\caption{Posterior distributions for HD~223869 (top) and HD~25311
(bottom). The latter model includes a linear acceleration $\dot{\gamma}$.
Dashed lines and contours denote the same percentiles and probability
levels as in Fig.~\ref{fig:corner_appendix_page1}.}
\label{fig:corner_appendix_page2}
\end{figure}
\end{appendix}
\makeatletter
\@ifundefined{NAT@testdef}{}{\NAT@swatrue\let\bibcite\NAT@testdef}
\makeatother
\end{document}